\documentclass[11pt,tightenlines,eqsecnum,floats,aps,amsmath,amssymb,nofootinbib,prd,shownopacs,floatfix]{revtex4}
\usepackage{graphicx}
\usepackage{epstopdf}
\usepackage{latexsym}
\usepackage{amssymb}
\usepackage{amsmath}
\usepackage{color}
\usepackage{mathrsfs}
\usepackage{xparse}
\usepackage{float}
\usepackage{mathtools}
\usepackage{multirow}
\usepackage[center]{subfigure}

\usepackage{xcolor}
\begin{document}
\renewcommand\arraystretch{2}
\newcommand{\bq}{\begin{equation}}
\newcommand{\eq}{\end{equation}}
\newcommand{\bqn}{\begin{eqnarray}}
\newcommand{\eqn}{\end{eqnarray}}
\newcommand{\nb}{\nonumber}
\newcommand{\cb}{\color{blue}}
\newcommand{\cc}{\color{cyan}}
\newcommand{\lb}{\label}
\newcommand{\cm}{\color{magenta}}
\newcommand{\rc}{\rho^{\scriptscriptstyle{\mathrm{I}}}_c}
\newcommand{\rd}{\rho^{\scriptscriptstyle{\mathrm{II}}}_c}
\NewDocumentCommand{\evalat}{sO{\big}mm}{%
  \IfBooleanTF{#1}
   {\mleft. #3 \mright|_{#4}}
   {#3#2|_{#4}}%
}
\newcommand{\PRL}{Phys. Rev. Lett.}
\newcommand{\PL}{Phys. Lett.}
\newcommand{\PR}{Phys. Rev.}
\newcommand{\CQG}{Class. Quantum Grav.}
\newcommand{\parallelsum}{\mathbin{\!/\mkern-5mu/\!}}
\renewcommand{\epsilon}{\varepsilon}

\title{From Big Bounce to Loitering Bounce: \\A Phase Diagram for Polymerized Geometry and Matter}

\author{Bao-Fei Li $^{1}$}
\email{libaofei@zjut.edu.cn}
\author{Sahil Saini $^{2}$}
\email{sahilsaini@gjust.org}
\author{Parampreet Singh$^{3,4}$}
\email{psingh@lsu.edu}
\affiliation{
$^{1}$ Institute for Theoretical Physics $\&$ Cosmology, Zhejiang University of Technology, Hangzhou, 310023, China\\
$^{2}$ Department of Physics, Guru Jambheshwar University of Science \& Technology, Hisar, Haryana 125001, India\\
$^{3}$ Department of Physics and Astronomy, Louisiana State University, Baton Rouge, LA 70803, USA\\
$^{4}$ Center for Computation and Technology,
Louisiana State University, Baton Rouge, LA 70803, USA}
\begin{abstract}
In loop quantum cosmology (LQC) the big bang is replaced by a big bounce, but an asymmetry has been built in from the start. Geometry is polymer quantized, while matter is kept in the Schr\"odinger representation. This is a structural gap, since LQC itself shows that the choice of representation can decide the fate of the singularity. We close this gap for a massless scalar field in a spatially flat universe by polymerizing matter along with geometry. 
Polymerized geometry and matter each set an upper bound on the energy density, and the ratio of the two bounds organizes the possible histories in a phase diagram. When the bound from geometry is lower, the universe undergoes the big bounce of LQC. 
When the bound from matter is lower, the big bounce is absent and the universe can approach static states of finite volume and vanishing energy density.
 The expanding universe then tends to the largest of these states in the infinite past, which results in a non-singular emergent universe without spatial curvature or tuning of initial data. A small perturbation turns this past into a loitering bounce if its energy is negative, and into a loitering passage through a sequence of static states if its energy is positive. Near these states the scalar field behaves as a phantom fluid at larger volume and as an ekpyrotic fluid at smaller volume, without any potential. When the two bounds are equal, new static states appear at the maximum density of LQC, and a small perturbation of either sign leads to a bounce at macroscopic volume. If the matter scale is set by the area gap, as in standard LQC for geometry, the big bounce is replaced by the emergent universe and, once perturbed, by the loitering passage or the loitering bounce. The big bounce, the emergent universe and the loitering bounce are thus different regimes of a single theory.

\end{abstract}

\maketitle

\section{Introduction}
\label{sec:intro}

Loop quantum cosmology (LQC) is a non-perturbative quantization of homogeneous spacetimes that uses the techniques of loop quantum gravity, in which the gravitational connection is polymer quantized, so that its holonomies are well defined operators while the connection itself is not, and geometric operators such as area have discrete spectra with a smallest non-zero eigenvalue, the area gap \cite{Rovelli_1998,ashtekar-lewandowski04,Thiemann:2007pyv}. LQC inherits this structure through holonomies over loops whose area is the area gap \cite{Ashtekar:2006wn}, and as a result the big bang singularity of Friedmann-Lema\^itre-Robertson-Walker (FLRW) universes is replaced by a quantum bounce \cite{Ashtekar:2006rx,Ashtekar:2006uz,Ashtekar:2006wn,Ashtekar:2011ni,Agullo:2016tjh,Li:2023dwy}. In LQC, quantum geometry bounds the energy density at a maximum value $\rho^{\rm LQC}_{\rm max} \approx 0.41\, \rho_{\rm Pl}$, where the Barbero-Immirzi parameter $\gamma$ is fixed by black hole entropy \cite{ashtekar-lewandowski04}. When this bound is reached the Hubble rate vanishes and a contracting branch of the universe is joined to an expanding one in a bounce. This quantum geometric bounce, also called the big bounce, is a swift event in the Planck regime. It is robust to the choice of initial states and to quantization ambiguities \cite{Ashtekar:2007em,Corichi:2008zb,Diener:2014hba}, and it persists in the presence of anisotropies \cite{Gupt:2011jh,Singh:2013ava,Diener:2017lde} and certain types of inhomogeneities \cite{Madrid}.

The quantum evolution underlying the big bounce is governed by difference equations, and for states which are macroscopic at late times it is accurately captured by an effective spacetime description \cite{Taveras:2008ke} that has been tested numerically for a wide range of states \cite{Diener:2014mia,Singh:2018rwa}. This description underlies the exploration of quantum geometric effects in phenomenology and the cosmic microwave background (see \cite{Agullo:2016tjh,Li:2023dwy,AgulloWangWilsonEwing:2023LQC} for recent reviews). It also shows that the resolution of singularities in LQC is generic. The effective spacetime is geodesically complete, with all strong curvature singularities resolved \cite{Singh:2009mz,Singh:2010qa,Singh:2011gp,Singh:2014fsy,Saini:2017ipg,Saini:2017ggt}. This is in sharp contrast to the classical theory, where the singularity theorems guarantee that an expanding, spatially flat universe filled with matter that satisfies the null energy condition is past incomplete \cite{hawking2023large}. Other programs avoid this conclusion through modifications of the gravitational or matter sector \cite{Brandenberger:2009yt,Cai:2011tc,Battarra:2014tga}. In LQC no specially tailored matter is needed, and the singularity is resolved by quantum geometry alone.

In standard LQC, however, one asymmetry has been built in from the start, namely that the gravitational sector is polymer quantized while the matter sector is quantized in the standard Schr\"odinger representation. The big bounce is therefore a property of quantized geometry alone, and in standard LQC matter is not placed on the same footing as geometry. We emphasize that this is a structural gap and not a technical simplification, because LQC itself shows that the way geometry is quantized can decide the fate of the singularity (see for example \cite{Singh:2003au, Singh:2016jsa, Saini:2018tto, Li:2018opr}). Polymer and Schr\"odinger quantizations of geometry agree to arbitrary accuracy over any finite interval at low curvature, yet the first replaces the big bang by a bounce while the second, the Wheeler-DeWitt theory, does not \cite{Ashtekar:2006uz,Ashtekar:2007em}.
If the choice of representation is so decisive for geometry, it can be equally decisive for matter, and the fate of the big bang remains open until both are polymerized together.

Background independence, the principle which leads loop quantum gravity to the polymer representation of geometry, does not single out geometry. Matter fields propagating on the quantum geometry are subject to the same requirement, and background independent quantizations of the scalar field lead naturally to polymer representations \cite{Kaminski:2005nc,Kaminski:2006ta}. If geometry is discrete, matter should inherit a compatible discreteness. Polymer quantization has been constructed for the electromagnetic field, for scalar fields and for general gauge fields \cite{varadarajan2000fock,varadarajan2001photons,ashtekar2001relation,Ashtekar:2002vh,Laddha:2010hp,Assanioussi:2022rkf}, its relation to the Schr\"odinger representation and its continuum limit are well understood \cite{ashtekar2003quantum,fredenhagen2006polymer,Corichi:2007tf,hossain2010background}, and scalar fields coupled to loop quantum gravity have also been quantized in this way in the full theory \cite{Domagala:2010bm,Domagala:2012tq}. These works establish polymer matter as a consistent framework, but their focus is on the formal aspects of quantization and not on the fate of the big bang. The natural setting to address the latter is a spatially flat universe with a massless scalar field. This is the model in which the big bounce was first established in LQC \cite{Ashtekar:2006rx,Ashtekar:2006uz,Ashtekar:2006wn}, with the scalar field in the Schr\"odinger representation, and any change in the fate of the big bang can then be traced directly to the polymerization of matter.

To polymerize the scalar field one must first decide which variable to polymerize. One option is the field itself, which was considered along with polymerized geometry in Ref.~\cite{Domagala:2012tq}. Since a massless field does not appear in the Hamiltonian, the result agrees with standard LQC. The choice of the variable is, however, not a matter of convenience. In the gravitational sector, the requirements that physics be independent of the fiducial cell and that the classical theory be recovered at large volume select the improved dynamics of LQC uniquely \cite{Corichi:2008zb}. The same requirements provide a guide for matter. The momentum of the field depends on the fiducial cell, but the momentum per unit physical volume does not, and it becomes small as the universe expands. The field is also independent of the cell, but it need not become small at large volume. In the presence of a potential, its polymerization would modify the potential even in the classical regime, with serious consequences for inflation. We are thus led to polymerize the momentum per unit physical volume, and this choice is not tied to the massless case. Since this variable determines the kinetic energy density, the big bounce may survive, shift, or give way to a different mechanism altogether. Which of these occurs, and what decides between them, remains largely unexplored.

Polymerized matter in cosmological spacetimes has been studied before with the gravitational sector left classical. For a massless scalar field, in the limit of vanishing spread in the momentum, this results in a series of unstable static states, and the solution which expands away from the first of these resembles an emergent universe \cite{Hossain:2009ru}. For Gaussian states of finite width, and in various extensions of the model, the curvature stays bounded but the universe is effectively de Sitter in the past and the spacetime is past incomplete \cite{Hossain:2009ru,Borde:2001nh,Hassan:2014sja,Hassan:2017cje,Ali:2017fhp}. Related work studied a deparametrized model, perturbations on a de Sitter background and spherically symmetric collapse \cite{Kreienbuehl:2013toa,Seahra:2012un,benitez2020critical,gambini2022covariant}. These results suggested that matter polymerization alone is not enough to resolve the big bang singularity \cite{Hassan:2017cje}. It was then natural to expect that once gravity is polymerized as well, quantum geometry would dominate, with the big bounce taking over and polymer matter becoming a minor correction. A recent study with both sectors polymerized, which found that the quantum bounce survives for Gaussian states with a shift in its location, seems to support this expectation \cite{Hassan_new}. Another study based on polymerization of the field variable found that while the global evolution of the universe gets modified, the quantum geometric bounce survives \cite{Paul:2025qtj}. In spite of these results, there is a reason to question whether the big bounce always survives when matter is polymerized. The big bounce occurs when the energy density reaches a critical value set by quantum geometry, and polymerization of matter changes precisely the way the energy density grows as the universe contracts. Which of the two effects sets in first cannot be decided by studying one sector alone or a limited range of parameters. Yet earlier works either kept gravity classical or considered Planckian values of the scalar momentum and volume, and the dynamics over the full range of the two discreteness scales has not been explored. The fate of the big bang when both geometry and matter are polymerized thus remains an open problem. As we show in this paper, the answer is quite surprising.

We find that the big bounce does not always survive, and that it is only one part of a larger phase diagram. The variable we polymerize is the rescaled momentum of the field, namely its momentum per unit physical volume. Alongside the polymerization scale $\lambda$ of standard LQC, whose square is the area gap, this introduces a matter polymerization scale $\lambda_\phi$, which has dimensions of area and which we treat as a free parameter. Each sector then sets one bound on the energy density. Polymerization of matter limits the density of the scalar field to a kinetic ceiling that is inversely proportional to $\lambda_\phi^2$, while polymerization of geometry limits the total density to the LQC value. The lower of the two decides the fate of a contracting universe, and the control parameter of the model is therefore the ratio of the kinetic ceiling to the LQC bound, which we denote by $\xi$. Classical gravity is included as the edge where $\lambda$ vanishes, so that the LQC bound is removed and $\xi$ tends to zero.

The value $\xi=1$ is a threshold, and the reason why this value is significant can be understood in a simple way. As the universe contracts, the energy density of the scalar field does not grow without limit. It rises to a peak, whose height is the kinetic ceiling, and then falls to zero at a finite volume. If the peak is higher than the LQC bound, which is the case $\xi>1$, the density reaches this bound on its way up and the universe undergoes a big bounce. If the peak is lower, which is the case $\xi<1$, the density never reaches the LQC bound and the big bounce does not occur. At $\xi=1$ the peak just touches the LQC bound. The Hubble rate then vanishes at the same point where the density stops growing. There is nothing to turn the contraction into an expansion, and a new static state appears at the LQC density. The threshold is thus not only a boundary between two regimes. It is a regime in itself, in which quantum geometry and polymer matter act together. (An example of the threshold case with $\xi=1$ leading to a cyclic universe was recently studied in Ref.~\cite{Paul:2025qtj}. However, it is based on polymerization of the field variable itself. Its dynamics is therefore different from the present case, and it has no static states.)

Two choices of the matter scale are natural. The first is to set $\lambda_\phi$ by the area gap, as is done for $\lambda$ in standard LQC. The same scale of quantum geometry then fixes the discreteness of both geometry and matter, and one finds $\xi\approx 0.046$. The second is to identify $\lambda_\phi$ with the Planck area, which gives $\xi\approx 1.22$. In either case the model has no free parameter beyond the Barbero-Immirzi parameter. The threshold occurs at $\lambda_\phi\approx 1.1\,\ell_{\rm Pl}^2$, so that the two choices fall on opposite sides of it. The big bounce survives if the matter scale is set by the Planck area. It is absent if this scale is set by the area gap, even though both choices are equally natural. Our framework does not rely on either of them, since any other matter scale is simply another value of $\xi$. As in earlier studies of polymer matter \cite{Hossain:2009ru,Hassan:2017cje,Hassan_new}, we assume that the effective description, which has been tested in LQC \cite{Taveras:2008ke,Diener:2014mia,Diener:2014hba}, remains valid when the scalar field is polymerized. We use it only for volumes much larger than the Planck volume and for scalar momenta large compared with Planckian values.

To isolate the effect of polymerizing matter, we first keep gravity classical, so that the kinetic ceiling is the only bound. The density of the scalar field is periodic in the rescaled momentum and vanishes at a discrete set of its values, each of which corresponds to a finite volume. These are the static states found earlier in Ref.~\cite{Hossain:2009ru}. Their volumes grow with the scalar momentum, so that the largest of them are macroscopic when this momentum is large, well inside the assumed domain of validity of the effective description. Each of them is an exact solution and an unstable saddle.

Since the static states lie at finite volume, one may expect that a contracting universe reaches the first of them in a finite time and comes to rest there. However, for the scalar field alone the time needed is infinite. The situation is similar to a ball which rolls without friction up a smooth hill. If the ball has exactly the energy needed to reach the top, it becomes slower and slower as it comes closer, and it does not reach the top in any finite time. In the same way, close to the static state a contracting universe slows down in proportion to its distance from it, and tends to it only in the infinite future. The expanding universe is the time reverse of this solution. It tends to the static state in the infinite past and is already expanding at every finite time. These are two separate solutions, and the universe does not arrive at the static state, wait there and then leave.

For the scalar field alone, the macroscopic expanding universe thus has an emergent past. It is flat, non-singular and geodesically complete, without any tuning of initial data. This is the solution whose resemblance to an emergent universe was noted in Ref.~\cite{Hossain:2009ru}, and it realizes in a spatially flat universe the emergent past of Eddington, Lema\^itre, and Ellis and Maartens \cite{Eddington1930,Lemaitre1931,EllisMaartens2004}, with the discreteness of the matter sector playing the role of the positive spatial curvature of the standard construction. Near a static state the volume stays on a long plateau, an extended phase that we call loitering. The effective equation of state of the field departs strongly from the stiff value in this region, taking large negative values on the side of larger volume, like a phantom fluid, and large positive values on the side of smaller volume, like an ekpyrotic fluid \textcolor{black}{\cite{Khoury:2001wf,Steinhardt:2001vw,Steinhardt:2001st}. In the ekpyrotic and cyclic models such an equation of state is obtained from a steep negative potential, and this is also the case in LQC, where the bounce is due to quantum geometry \cite{Cailleteau:2009fv,Brown:2024ekp}. Here it results from the polymerization of matter alone, without any potential.}

A pertinent question is whether this emergent past survives a small perturbation. The picture of the ball suggests that it does not. A ball with slightly more energy passes over the top, and a ball with slightly less energy turns back. Both are very slow near the top, but they spend only a finite time there. We find that the universe behaves in the same way, and that the outcome is decided by the sign of the energy of the perturbation. We denote minus this energy by $\varepsilon$, so that the ordinary case of positive energy has $\varepsilon<0$, while a perturbation with negative energy, which we include as the mirror case, has $\varepsilon>0$. For $\varepsilon<0$ a contracting universe loiters near each static state in turn and moves through the whole sequence toward smaller volume. This is the loitering passage. For $\varepsilon>0$ it loiters only near the first static state it reaches, where it turns around. This is the loitering bounce. The total energy density vanishes at this bounce, whereas at a big bounce it equals the LQC value, and we use the two names in this sense throughout the paper. The solution with $\varepsilon=0$ is thus a critical solution which separates loitering bounces from loitering passages.

In our numerical solutions we model the perturbation by pressureless dust, because its energy in the fiducial cell is constant and a single number then describes it. It should be emphasized that our results do not depend on this choice. Near a static state of vanishing density the energy density of the scalar field becomes arbitrarily small, so that any other energy density which stays finite there becomes the larger of the two. The same is true at the threshold, where the perturbation competes with the small difference between the density of the scalar field and the LQC bound. A small fluctuation of a different origin, such as radiation, therefore leads to the same outcomes as dust for the same sign of its energy. Its form and size affect only the time spent near a static state, and the dependence on the size is only logarithmic. This holds as long as the sign of the energy does not change during the evolution. If it does, one expects that the sign at each static state decides whether the universe passes it or turns around, so that even richer histories become possible.

The two outcomes have opposite consequences for the singularity. We call the singularity resolved when the volume stays bounded away from zero along the whole past evolution and the energy density, the Hubble rate and its time derivative stay finite. This includes an orbit that approaches a fixed point only in the infinite past, since $t$ is proper time and such an orbit is past complete. With classical gravity the loitering bounce is non-singular, but the loitering passage continues toward ever smaller volume. Far below the Planck volume the energy density of a perturbation such as dust exceeds that of the scalar field, and the effective equations lead to a big bang singularity as in the classical theory. Matter polymerization alone therefore does not give a robust resolution.

When gravity is polymerized as well, quantum geometry offers a second mechanism of resolution. For $\xi<1$, which is the regime of the area gap, this mechanism remains out of reach of the scalar field, and the evolutions are qualitatively those of classical gravity. When $\varepsilon<0$ the total density reaches the LQC bound only once the energy density of the perturbation has become comparable to it. For the small perturbation considered here this happens far below the Planck volume, where the effective description is not expected to hold. For $\xi>1$, which is the regime of the Planck area, the constraint forbids a band of the rescaled momentum. The branch that reaches large volume is then cut off from the static states, and the contracting universe undergoes a big bounce at the LQC bound. Away from the threshold the bounce occurs without loitering, and a small perturbation of either sign leaves it practically unchanged. This does not mean that polymer matter plays no role. The bounce takes place at a smaller volume than in standard LQC for the same scalar momentum, and the scalar field is no longer a stiff fluid there. For the Planck area it is nearly pressureless at the bounce. These differences disappear as $\xi$ increases and standard LQC is recovered, while close to the threshold the equation of state at the bounce approaches that of a cosmological constant.

At the threshold the two mechanisms come together. The new static states at the LQC bound are produced by neither sector on its own. There the scalar field has the equation of state of a cosmological constant, although the universe does not expand. For $\varepsilon=0$ the past is again emergent, now with the expanding universe tending in the infinite past to the largest of these states, at the maximal density the theory allows. A small perturbation decides on which side of this balance the universe falls. For $\varepsilon<0$ the additional energy lets the total density reach the LQC bound just before the scalar field reaches its peak, and quantum geometry reverses the contraction. Unlike the big bounce away from the threshold, this one takes place on a long plateau in the volume, and we call it a big bounce with loitering. For $\varepsilon>0$ the total density stays just below the LQC bound. The universe then loiters near this state but continues to contract, undergoes a loitering bounce near the first static state of vanishing density, and loiters again at the LQC density on the way out. In this way both mechanisms act in a single history, with quantum geometry shaping the two loitering phases and polymer matter reversing the contraction. The threshold is therefore the smallest value of $\xi$ at which the singularity is resolved at macroscopic volume for either sign of $\varepsilon$, apart from an extremely narrow interval just below it whose width is set by the energy of the perturbation. Of the two natural choices of the matter scale only the Planck area meets this condition.

\begin{figure*}[tbh!]
\centering
\includegraphics[width=0.9\textwidth]{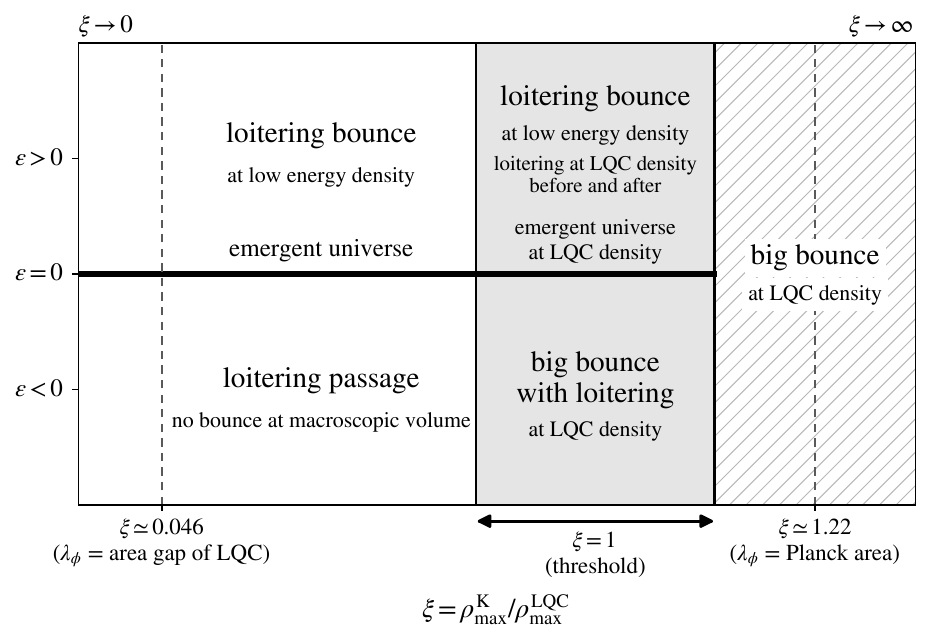}
\caption{Phase diagram of singularity resolution for a massless scalar field with both gravity and matter polymerized, as a function of $\xi=\rho^{\rm K}_{\rm max}/\rho^{\rm LQC}_{\rm max}$ and of the sign of $\varepsilon$, where $-\varepsilon$ is the energy of a small perturbation, so that $\varepsilon<0$ is the ordinary case of positive energy. The horizontal axis is not to scale, and the threshold $\xi=1$, which is a single value of $\xi$, is stretched into a shaded strip, as shown by the double arrow, to display the three outcomes there. The left edge, $\xi\to0$, corresponds to classical gravity with polymer matter, and the right edge, $\xi\to\infty$, to standard LQC, where matter is not polymerized. The dashed lines mark the two natural choices of the matter scale. For $\xi<1$ the scalar density cannot reach $\rho^{\rm LQC}_{\rm max}$. The critical solution with an emergent past lies on the line $\varepsilon=0$, and a small perturbation turns it into a loitering bounce or a loitering passage. At the threshold the two density bounds coincide and the emergent past is at the LQC density. A small perturbation then leads to a macroscopic bounce for either sign of $\varepsilon$. For $\varepsilon<0$ it is a big bounce at the LQC density, which takes place while the universe loiters. For $\varepsilon>0$ it is a loitering bounce at low energy density, and the universe also loiters at the LQC density before and after it. For $\xi>1$ the contracting universe undergoes a big bounce at $\rho^{\rm LQC}_{\rm max}$ for either sign of $\varepsilon$. The outcomes depend on the sign of the energy of the perturbation and not on its form.}
\label{fig:phase}
\end{figure*}

These results organize singularity resolution with both sectors quantized into the phase diagram of Fig.~\ref{fig:phase}. The big bounce of quantized geometry and the loitering bounce of quantized matter are not competing scenarios, but limiting regimes of one theory. Earlier analyses probe only parts of this map. Standard LQC with Schr\"odinger matter is the edge $\xi\to\infty$, where the matter lattice scale vanishes \cite{Ashtekar:2006wn,Ashtekar:2011ni}. The opposite edge $\xi\to 0$ is that of classical gravity with polymer matter, where earlier conclusions rest on the effective description at sub-Planckian volumes \cite{Hossain:2009ru,Hassan:2017cje}. In contrast, for large scalar momentum the largest static states lie at macroscopic volume. The bounce found in Ref.~\cite{Hassan_new} with both sectors polymerized, for Gaussian states, has the same geometric origin as the big bounce of this diagram. To our knowledge, the loitering passage, the loitering bounce and the fate of the static states in the presence of quantum geometry have not been studied before. We regard the synthesis of the two sectors in one framework, over the full range of the two discreteness scales, as the main contribution of this paper. The loitering phases also fix the background on which cosmological perturbations evolve, and may therefore leave an imprint of polymerized matter on the primordial spectrum and on the cosmic microwave background.

The paper is organized as follows. In Sec.~\ref{sec:poly} we introduce polymer quantization of the scalar field and the effective dynamics in both gravitational settings. In Sec.~\ref{sec:classical} we treat the massless field with classical gravity and study the static states and the emergent past, and in Sec.~\ref{sec:dust} we show that this emergent past is unstable to a small perturbation, which we take to be pressureless dust with a constant energy of either sign in the fiducial cell. In Sec.~\ref{sec:polygrav} we turn to polymerized gravity without the perturbation and study the three regimes set by the parameter $\xi$ and the full family of static states, and in Sec.~\ref{sec:pgoffset} we add the same dust perturbation and examine the way the sign of $\varepsilon$ affects the history and the resolution of the singularity in each regime. We summarize our results in Sec.~\ref{sec:summary}. Throughout we use units with $\hbar=c=1$ and keep Newton's constant $G$ explicit, except in the numerical evolutions, where we set it to unity, so that all numerical values are in Planck units.

\section{Polymerized geometry and matter: \\effective dynamics and density bounds}

\label{sec:poly}

 We begin with the phase space and the Hamiltonian constraint of a spatially flat FLRW universe with a massless scalar field, and we then polymerize the scalar field, which introduces the new scale $\lambda_\phi$. We first keep the geometric sector classical, since this isolates the dynamics that follow from matter polymerization alone, and these dynamics are analyzed in Sec.~\ref{sec:classical}. We then polymerize the geometry as well, using the improved dynamics of LQC. In this case each sector bounds the energy density, and the ratio $\xi$ of the two bounds controls the dynamics, which is the subject of Sec.~\ref{sec:polygrav}.

\subsection{Classical phase space}
\label{sec:classicalphase}

We consider a spatially flat FLRW universe with a metric 
\begin{equation}
\mathrm{d}s^2=-\mathrm{d}t^2+a^2(t)\,\delta_{ij}\,\mathrm{d}x^i \mathrm{d}x^j
\end{equation} 
that is sourced by a homogeneous massless scalar field $\phi$. We obtain the phase space from a symmetry reduction of the connection formulation of general relativity, which is the starting point of loop quantum gravity \cite{ashtekar-lewandowski04,Rovelli_1998,Thiemann:2007pyv}. The variables are the Ashtekar-Barbero connection $A^i_a=\Gamma^i_a+\gamma K^i_a$ and the densitized triad $E^a_i$, where $\Gamma^i_a$ is the spin connection and $K^i_a$ is the extrinsic curvature. We fix the Barbero-Immirzi parameter to $\gamma\simeq 0.2375$ using black hole entropy \cite{ashtekar-lewandowski04}. Since the spatial sections are non-compact, we restrict all integrals to a fiducial cell of volume $V_o$, and physical results do not depend on this choice \cite{Ashtekar:2006wn,Ashtekar:2011ni}. For flat sections the spin connection vanishes, and homogeneity and isotropy then reduce the connection and the triad to two variables, $c=\gamma V_o^{1/3}\dot a$ and $|p|=V_o^{2/3}a^2$, with $\{c,p\}=8\pi G\gamma/3$. We choose the lapse $N=1$, such that $t$ is proper time. In the quantum theory the connection is not an operator and only its holonomies are, so that $c$ enters only through exponentials. This is the origin of the polymerization of geometry.

The matter variables satisfy $\{\phi,p_\phi\}=1$, and for $N=1$ the momentum of the cell is $p_\phi=v\dot\phi$, which scales with $V_o$. For the gravitational sector we use the variables
\begin{equation}
b=\frac{c}{|p|^{1/2}},\qquad v=|p|^{3/2},\qquad \{b,v\}=4\pi G\gamma ,
\label{eq:bv}
\end{equation}
where $v=V_oa^3$ is the physical volume of the fiducial cell. The variable $b$ does not change under rescaling of the cell while $v$ is proportional to $V_o$. This distinction will guide our choice of the matter variable to polymerize.
The gravitational part of the Hamiltonian constraint is $-3vb^2/(8\pi G\gamma^2)$ and the matter part is $p_\phi^2/(2v)$, so that the constraint is
\begin{equation}
\mathcal{H}_{\rm cl}=-\frac{3vb^2}{8\pi G\gamma^2}+\frac{p_\phi^2}{2v}\approx 0 .
\label{eq:Hclass}
\end{equation}
Hamilton's equations give $\dot v=3vb/\gamma$, so that $b=\gamma H$, where $H=\dot v/(3v)$ is the Hubble rate. The Hamiltonian constraint results in the Friedmann equation with energy density $\rho$,
\begin{equation}
H^2=\frac{8\pi G}{3}\,\rho,\qquad \rho=\frac{p_\phi^2}{2v^2}.
\label{eq:FriedmannClass}
\end{equation}
Since the field has no potential, $\phi$ is cyclic and $p_\phi$ is conserved. 
The energy density thus grows as $v^{-2}$ and diverges as $v\to 0$. The scalar field is a stiff fluid with $w=1$. The expanding solution begins in a big bang singularity, and the contracting solution ends in a big crunch singularity.

\subsection{Polymerization of the scalar field}
\label{sec:polymerization}

Polymer quantization represents the Weyl algebra in such a way that finite translations are well defined and infinitesimal translations are not. Thus, the exponential of the polymerized variable is an operator while the variable itself is not. This brings a discreteness scale into the theory \cite{Ashtekar:2002vh,ashtekar2003quantum,Corichi:2007tf}. For the scalar field we must choose which variable to polymerize. Variables related by a canonical transformation are equivalent classically. However, their polymerizations can give inequivalent quantum theories, and the choice must therefore be made on physical grounds \cite{Corichi:2007tf,Corichi:2008zb}. We use the criteria which single out the improved dynamics in the gravitational sector of LQC \cite{Corichi:2008zb}. The polymerized variable must be invariant under rescaling of the spatial coordinates and under rescaling of the fiducial cell, $V_o\to\alpha^3V_o$, because these auxiliary structures are used only to construct the phase space and physics cannot depend on them. All the variables at hand satisfy the first requirement. For the second, note that $p_\phi\to\alpha^3p_\phi$ and $v\to\alpha^3 v$, so that $p_\phi$ itself is excluded. The invariant matter variables are $\phi$ and the rescaled momentum, which is the momentum per unit physical volume,
\begin{equation}
P_\Phi\equiv\frac{p_\phi}{v}.
\label{eq:PPhi}
\end{equation}
In addition, the polymer corrections must vanish in the classical regime of large volume. At fixed $p_\phi$ the variable $P_\Phi$ decreases as $v$ grows, so this requirement is met. Polymerizing $\phi$ would have no effect, since $\phi$ does not appear in the Hamiltonian of a massless scalar field. This leaves $P_\Phi$.

The variable $P_\Phi$ also has a direct physical meaning. Classically $P_\Phi=\dot\phi$ for $N=1$, and the energy density is the kinetic term, $\rho=P_\Phi^2/2$. The combination $\sqrt{G}\,P_\Phi$ has the dimension of $b$, an inverse length. Thus, polymerizing $P_\Phi$ is the matter counterpart of polymerizing $b$ in the geometric sector. In the polymer representation the operator $\exp(i\lambda_\phi P_\Phi)$ is well defined and $P_\Phi$ is not \cite{Ashtekar:2002vh,ashtekar2003quantum}. At the effective level this results in the replacement
\begin{equation}
P_\Phi\;\longrightarrow\;\frac{\sin(\lambda_\phi P_\Phi)}{\lambda_\phi} .
\label{eq:replace}
\end{equation}
The kinetic term $vP_\Phi^2/2$ then becomes $v\sin^2(\lambda_\phi P_\Phi)/(2\lambda_\phi^2)$. For $\lambda_\phi P_\Phi\ll1$ one has $\sin(\lambda_\phi P_\Phi)/\lambda_\phi\simeq P_\Phi$. The polymerized kinetic term therefore differs from the classical one only by a relative correction of order $(\lambda_\phi P_\Phi)^2$, and we recover the classical kinetic term. Note that $\sin(\lambda_\phi P_\Phi)/\lambda_\phi$ is periodic in $P_\Phi$ and bounded in magnitude by $1/\lambda_\phi$, such that the kinetic energy density cannot exceed $1/(2\lambda_\phi^2)$.

The lattice parameter $\lambda_\phi$ is the matter analog of the gravitational scale $\lambda$. It is a new scale of the theory, and the quantization does not fix its value. The two scales have different dimensions. Since $b$ is an inverse length, $\lambda$ is a length, whereas $\lambda_\phi$ multiplies $P_\Phi$ and is an area. Each scale sets a maximal energy density, and we compare the two in Sec.~II~D.

\subsection{Effective dynamics of polymer matter with classical gravity}
\label{sec:unpolygrav}

In LQC an effective Hamiltonian captures the quantum evolution of semiclassical states of a massless scalar field with high accuracy, even in the Planck regime \cite{Taveras:2008ke,Diener:2014mia,Diener:2014hba}. We adopt the same effective description for the polymerized scalar field, as in earlier studies of polymer matter \cite{Hossain:2009ru,Hassan:2017cje,Hassan_new}. We assume that it holds for volumes much larger than the Planck volume and for scalar momenta large compared with Planckian values. These are conditions on the volume and on the scalar momentum and not on the density. Under this assumption the description can be applied at the LQC density as long as the volume is macroscopic \cite{Diener:2014mia}.

We first keep the geometric sector classical. The effective Hamiltonian constraint is
\begin{equation}
\mathcal{H}=-\frac{3vb^2}{8\pi G\gamma^2}+\frac{v}{2\lambda_\phi^2}\sin^2\!\left(\frac{\lambda_\phi p_\phi}{v}\right)\approx 0 .
\label{eq:Hunpoly}
\end{equation}
In the absence of a potential the matter term is purely kinetic and gives the energy density
\begin{equation}
\rho=\frac{\sin^2(\lambda_\phi P_\Phi)}{2\lambda_\phi^2}.
\label{eq:rhoP}
\end{equation}
The pressure follows from $P=-\partial(v\rho)/\partial v$ at fixed $p_\phi$,
\begin{equation}
P=\frac{\lambda_\phi P_\Phi\sin(2\lambda_\phi P_\Phi)-\sin^2(\lambda_\phi P_\Phi)}{2\lambda_\phi^2}.
\label{eq:pressure}
\end{equation}
On the constraint surface, Hamilton's equations are
\begin{equation}
\dot v=\frac{3vb}{\gamma},\qquad \dot b=-4\pi G\gamma\,(\rho+P).
\label{eq:eomunpoly1}
\end{equation}
We also have $\dot\phi=\sin(2\lambda_\phi P_\Phi)/(2\lambda_\phi)$. Since $p_\phi$ is conserved, $P_\Phi\propto 1/v$ and $\dot P_\Phi=-3HP_\Phi$. The Hamiltonian constraint leads to the Friedmann equation~\eqref{eq:FriedmannClass}, now with the polymerized $\rho$ of Eq.~\eqref{eq:rhoP}. The Raychaudhuri equation turns out to be $\dot H=-4\pi G(\rho+P)$.

In this description, the energy density of the polymerized scalar field is purely kinetic and it is bounded,
\begin{equation}
\rho\le\rho^{\rm K}_{\rm max}=\frac{1}{2\lambda_\phi^2},
\label{eq:rkebound}
\end{equation}
with the bound reached at $\lambda_\phi|P_\Phi|=\pi/2$. We refer to $\rho^{\rm K}_{\rm max}$ as the kinetic ceiling. The equation of state is also modified, and it is given by
\begin{equation}
w=2\lambda_\phi P_\Phi\cot(\lambda_\phi P_\Phi)-1 .
\label{eq:w}
\end{equation}
At large volume $\lambda_\phi P_\Phi\to 0$ and $w\to 1$, which is the classical stiff fluid. At $\lambda_\phi|P_\Phi|=\pi/2$ one has $w=-1$, and as $\lambda_\phi|P_\Phi|\to\pi$ from below, $w\to-\infty$. The energy conditions are no longer guaranteed.  From Eqs.~\eqref{eq:rhoP} and~\eqref{eq:pressure} we obtain
\begin{equation}
\rho+P=\frac{P_\Phi\sin(2\lambda_\phi P_\Phi)}{2\lambda_\phi}=P_\Phi\,\dot\phi .
\label{eq:NEC}
\end{equation}
This is negative for $\pi/2<\lambda_\phi|P_\Phi|<\pi$, where the velocity of the scalar field has the opposite sign to its momentum. The null energy condition is therefore violated in this band, which repeats with period $\pi$, and here $\dot H>0$. In standard LQC the density bound comes from polymerizing geometry and requires no violation of the energy conditions. Here both the kinetic ceiling and the violation of the null energy condition result from polymerizing matter. The periodicity of the kinetic term also allows states with $\lambda_\phi P_\Phi=n\pi$, at which the energy density vanishes at finite volume. These states have no classical analog and they are the subject of Sec.~\ref{sec:classical}.

\subsection{Polymerized gravity with polymer matter}
\label{sec:combined}

In LQC the geometric sector is quantized with the improved dynamics, which is the unique prescription that is free from dependence on the fiducial cell and consistent with general relativity at low curvature \cite{Ashtekar:2006wn,Corichi:2008zb}. At the effective level it replaces $b$ by $\sin(\lambda b)/\lambda$ in the gravitational part of the constraint. Here $\lambda=\sqrt{\Delta}$ and $\Delta=4\sqrt{3}\pi\gamma\,\ell_{\rm Pl}^2$ is the area gap, such that $\lambda\simeq 2.27\,\ell_{\rm Pl}$. With both sectors polymerized the effective Hamiltonian constraint becomes
\begin{equation}
\mathcal{H}=-\frac{3v}{8\pi G\gamma^2\lambda^2}\sin^2(\lambda b)+\frac{v}{2\lambda_\phi^2}\sin^2\!\left(\frac{\lambda_\phi p_\phi}{v}\right)\approx 0 .
\label{eq:Hcomb}
\end{equation}
Hamilton's equations give 
\begin{equation}
\dot v=\frac{3v}{2\gamma\lambda}\sin(2\lambda b),\qquad \dot b=-4\pi G\gamma\,(\rho+P),
\label{eq:eomcomb1}
\end{equation}
where $\dot\phi$ and $\dot p_\phi$ are as before, and $\rho$ and $P$ are given by Eqs.~\eqref{eq:rhoP} and~\eqref{eq:pressure}. The Hubble rate is $H=\dot v/3 v = \sin(2\lambda b)/(2\gamma\lambda)$. On the constraint surface $\sin^2(\lambda b)=\rho/\rho^{\rm LQC}_{\rm max}$, and this results in the modified Friedmann and Raychaudhuri equations
\begin{equation}
H^2=\frac{8\pi G}{3}\,\rho\left(1-\frac{\rho}{\rho^{\rm LQC}_{\rm max}}\right),\qquad
\dot H=-4\pi G\,(\rho+P)\left(1-\frac{2\rho}{\rho^{\rm LQC}_{\rm max}}\right),
\label{eq:FriedmannMod}
\end{equation}
with
\begin{equation}
\rho^{\rm LQC}_{\rm max}=\frac{3}{8\pi G\gamma^2\lambda^2}\simeq 0.41\,\rho_{\rm Pl}.
\label{eq:rmax}
\end{equation}
These equations have the same form as in LQC with matter in the Schr\"odinger representation. Since $\sin^2(\lambda b)\leq 1$, the total energy density is bounded by $\rho_{\rm max}^{\rm LQC}$. In the effective description of the spatially flat isotropic model, this bound resolves all strong curvature singularities without assuming an energy condition \cite{Singh:2009mz}. It does not, however, determine whether a contracting universe reaches the bound at a macroscopic volume, and this is where polymer matter becomes important.

With both sectors polymerized, the scalar density is bounded by $\rho_{\rm max}^{\rm K}$ and the total density by $\rho_{\rm max}^{\rm LQC}$. It is useful to introduce their ratio as the dimensionless parameter
\begin{equation}
\xi\equiv\frac{\rho^{\rm K}_{\rm max}}{\rho^{\rm LQC}_{\rm max}}=\frac{4\pi\gamma^2}{3}\,\frac{G\lambda^2}{\lambda_\phi^2}.
\label{eq:xi}
\end{equation}
The ratio is below one when the matter bound is the lower of the two, and it is above one when the LQC bound is the lower one. The value $\xi=1$ corresponds to $\lambda_\phi=\sqrt{4\pi/3}\,\gamma\sqrt{G}\,\lambda\simeq 0.486\,\sqrt{G}\,\lambda$. In Planck units this is $\lambda_\phi\approx 1.1\,\ell_{\rm Pl}^2$. The two natural choices of the matter scale discussed in the Introduction fall on opposite sides of this value. If $\lambda_\phi$ is set by the area gap one finds $\xi\approx 0.046$, and if it is set by the Planck area one finds $\xi\approx 1.22$. Note that $\xi$ is defined only when the geometry is polymerized. With classical gravity there is no LQC bound  and $\rho^{\rm K}_{\rm max}$ is the only bound. Thus, the two scales $\lambda$ and $\lambda_\phi$ define a two-parameter family of models, which contains classical gravity as one of its edges. In the limit $\lambda\to0$ one has $\sin^2(\lambda b)/\lambda^2\to b^2$ and $\rho^{\rm LQC}_{\rm max}\to\infty$, which is $\xi\to0$. Equation~\eqref{eq:Hcomb} then reduces to Eq.~\eqref{eq:Hunpoly}, the model of Sec.~\ref{sec:unpolygrav} with classical gravity. In the limit $\lambda_\phi\to0$ one has $\sin^2(\lambda_\phi p_\phi/v)/(2\lambda_\phi^2)\to p_\phi^2/(2v^2)$ and $\rho^{\rm K}_{\rm max}\to\infty$, which is $\xi\to\infty$. In this case Eq.~\eqref{eq:Hcomb} reduces to the effective Hamiltonian of standard LQC with a massless scalar field \cite{Ashtekar:2006wn,Taveras:2008ke}. Its density is bounded by $\rho^{\rm LQC}_{\rm max}$ and it has a single bounce. 

Equating the matter and geometric expressions for the density on the constraint surface gives
\begin{equation}
\sin^2(\lambda b)=\xi\,\sin^2(\lambda_\phi P_\Phi).
\label{eq:anglerel}
\end{equation}
The competition between the two bounds is the source of the phase structure identified in this paper. Let us first consider the scalar field alone. Since both sines are bounded by one, its energy density can reach only the lower of the two bounds, unless they coincide.

For $\xi<1$ the kinetic ceiling is the lower one. On the branch connected to $b=0$ the angle $\lambda b$ cannot exceed $\arcsin\sqrt{\xi}<\pi/2$, and the geometric bounce, which needs $\lambda b=\pi/2$, cannot occur. Relative to classical gravity, the corrections in Eq.~\eqref{eq:FriedmannMod} are at most $\xi$ for $H^2$ and $2\xi$ for $\dot H$, and the static states remain at $\lambda_\phi P_\Phi=n\pi$. A universe contracting from large volume then approaches the first of these states in the infinite future. For $\xi=1$ the two bounds coincide, and both sines can equal one at the same point. The Hubble rate and its time derivative then vanish together, and a new static state appears at the LQC density. A universe contracting from large volume approaches this state in the infinite future. It neither bounces nor reaches the static states of vanishing density. The threshold is thus a regime in itself.  For $\xi>1$ the LQC bound is the lower one and the constraint forbids a band of values of $\lambda_\phi P_\Phi$. A universe contracting from large volume then bounces at $\rho_{\rm max}^{\rm LQC}$ before it can approach the static states of the matter sector.

In the absence of a perturbation, $\xi$ alone fixes the orbits in the plane of $\lambda_\phi P_\Phi$ and $\lambda b$, because the constraint then contains no other parameter. The scale $\lambda$ only sets the unit of time, while $p_\phi$ together with $\lambda_\phi$ sets the volume scale. A small perturbation adds its energy to the constraint, and near a static state the sign of this energy decides the outcome. The parameter $\xi$ and this sign are the two axes of the phase diagram in Fig.~\ref{fig:phase}. We study the effect of the perturbation with classical gravity in Sec.~\ref{sec:dust}, the role of $\xi$ without the perturbation in Sec.~\ref{sec:polygrav}, and the two together in Sec.~\ref{sec:pgoffset}.

\section{Polymerized massless scalar field with classical gravity: \\ the emergent universe}
\label{sec:classical}

In this section gravity is classical and the only quantum ingredient is the polymerization of the matter momentum. The potential vanishes, so $\phi$ is cyclic and $p_\phi$ is conserved. We take $p_\phi>0$, since the sign of $p_\phi$ is reversed by $\phi\to-\phi$. The dynamics then reduces to one degree of freedom, the volume $v$. As a function of $v$ the energy density is now bounded, and it vanishes at a series of finite volumes, each of which is an unstable static state. We first locate these states and find the time needed to approach them. We then follow the macroscopic expanding universe backward in time and show that its past is emergent, and finally illustrate this with a numerical solution of Hamilton's equations. Whether this past survives a small perturbation is the subject of Sec.~\ref{sec:dust}.

\subsection{Static states}
\label{sec:static}

With the constraint of Eq.~\eqref{eq:Hunpoly} imposed and $b=\gamma H$, the Friedmann equation is
\begin{equation}
H^2=\frac{8\pi G}{3}\,\rho,\qquad \rho=\frac{1}{2\lambda_\phi^2}\sin^2q,\qquad q\equiv\frac{\lambda_\phi p_\phi}{v},
\label{eq:Friedmann0}
\end{equation}
where $\rho$ is the density of Eq.~\eqref{eq:rhoP} and $q=\lambda_\phi P_\Phi$ is the dimensionless rescaled momentum. The density is bounded by the kinetic ceiling $\rho^{\rm K}_{\rm max}=1/(2\lambda_\phi^2)$, and the Hubble rate at the ceiling is
\begin{equation}
H^{\rm K}_{\rm max}\equiv\sqrt{\frac{8\pi G\,\rho^{\rm K}_{\rm max}}{3}}=\frac{1}{\lambda_\phi}\sqrt{\frac{4\pi G}{3}} .
\label{eq:Hkmax}
\end{equation}
Since $\dot v=3vH$, the volume on the expanding branch obeys
\begin{equation}
\dot v=3H^{\rm K}_{\rm max}\,v\,|\sin q|,\qquad H=H^{\rm K}_{\rm max}\,|\sin q| .
\label{eq:vdot0}
\end{equation}
The right hand side vanishes wherever the sine vanishes, that is at $q=n\pi$. This happens at the volumes
\begin{equation}
v_n=\frac{\lambda_\phi p_\phi}{n\pi},\qquad n=1,2,3,\ldots
\label{eq:vn}
\end{equation}
At $v_n$ the energy density vanishes, and as a result, $b$, $\rho+P$ and $\dot\phi=\sin(2q)/(2\lambda_\phi)$ vanish. Thus, all time derivatives of the phase space variables vanish together, and a universe with this volume and $b=0$ remains there at all times. We identify these as the static states. They are exact solutions of the equations of motion. We label the state at $v_n$ as $S_n$.

The static states are a direct consequence of polymerizing the matter momentum. In the classical theory the kinetic density $p_\phi^2/(2v^2)$ is positive at every finite volume, and it becomes small only at large volume. With polymerized matter it is periodic in $q$ and vanishes whenever $q$ is a multiple of $\pi$. For large $p_\phi$ the volumes $v_n$ of the first static states are macroscopic, where the effective description is assumed to hold.

The static states are unstable. Linearizing Eq.~\eqref{eq:vdot0} about $v_n$, a displacement toward larger volume on the expanding branch grows as $e^{\mu_n t}$, with
\begin{equation}
\mu_n = 3 n \pi H_{\rm max}^{\rm K},
\end{equation}
so that the static states at smaller volume are more strongly unstable. On the contracting branch the same displacement decreases as $e^{-\mu_n t}$. Each static state is therefore a saddle. On its side of larger volume, one orbit tends to it as $t\to\infty$ and another tends to it as $t\to-\infty$.

Let us now follow a macroscopic expanding universe backward in time. Its volume decreases toward $v_1$, and $q$ increases toward $\pi$. As the universe comes closer to $S_1$ the Hubble rate becomes smaller, and the volume changes more and more slowly. Close to $S_1$, the distance from $v_1$ decreases by the same factor in each equal interval of time. It becomes smaller and smaller, but it never becomes zero. This conclusion does not depend on the linearization. From Eq.~\eqref{eq:vdot0}, the time $T$ needed to go backward from $q_0$ to $q$, with $q_0 < q < \pi$, is
\begin{equation}
T = \frac{1}{3 H^{\rm K}_{\rm max}} \int_{q_0}^{q} \frac{dq'}{q' \sin q'} \;\geq\; \frac{1}{\mu_1} \ln \frac{\pi - q_0}{\pi - q} ,
\label{eq:timebound}
\end{equation}
where we used $\sin q' \leq \pi - q'$ and $q' < \pi$. The right hand side grows without limit as $q \to \pi$. Thus the expanding universe has no moment at which it left $S_1$. It is close to $S_1$ in the distant past, and tends to it only as $t \to -\infty$. The contracting universe is the time reverse of this solution. It approaches $S_1$ in the same way, and tends to it only as $t \to \infty$. The other static states are also approached only in infinite time.  These results hold when the scalar field is the only source of energy. If a small amount of another energy is added, the time spent near a static state becomes finite, as we show in Sec.~\ref{sec:dust}. With polymerized gravity the approach to a static state again takes an infinite time, as we show in Sec.~\ref{sec:polygrav}.

\subsection{The emergent universe and its equation of state}
\label{sec:exact}
\label{sec:eos}
On the expanding branch $b = \gamma H^{\rm K}_{\rm max} |\sin q|$, which vanishes only at the static states. An expanding universe with a volume between $v_{n+1}$ and $v_n$ therefore stays between these two volumes at all times. It tends to $S_{n+1}$ in the past and to $S_n$ in the future. Since $S_1$ has the largest volume of all the static states, a universe with volume larger than $v_1$ expands without limit and reaches the classical regime of large volume. This is the solution which describes our macroscopic universe. The expanding orbits thus form the sequence
\begin{equation}
\cdots\;\to\;S_3\;\to\;S_2\;\to\;S_1\;\to\;\text{large volume},
\label{eq:chain}
\end{equation}
where each arrow is a separate orbit that takes an infinite time to traverse. No orbit continues from one link to the next. A solution that is not itself static lies on exactly one link of this sequence.

Every expanding solution that reaches large volume lies on the last link, and is therefore unique up to a shift of $t$. It tends to $S_1$ as $t\to-\infty$ and its volume never turns around. This requires no tuning of initial data, and it is the critical solution discussed in Sec.~\ref{sec:intro}. Its time reverse is a contracting universe which does not collapse, and whose volume tends to $v_1$ as $t\to\infty$. We identify the expanding solution as an emergent universe in the sense of Refs.~\cite{Eddington1930,Lemaitre1931,EllisMaartens2004}. In those works the spatial sections are closed and the universe must be perturbed out of the static state. Here the spatial sections are flat, and no perturbation is needed to start the expansion, since the solution is already expanding at every finite time.

The expansion is driven by the polymerized scalar field itself. Close to $S_1$ the energy density and the Hubble rate are almost zero, and for the universe to emerge the Hubble rate must grow. In a spatially flat universe with classical gravity this requires $\rho+P<0$, which is a violation of the null energy condition. A massless scalar field in the Schr\"odinger representation has $\rho+P = 2\rho$ and cannot provide this. With polymerized matter, $\rho+P$ is negative for volumes between $v_1$ and $2v_1$. In this band the Hubble rate grows from almost zero near $S_1$ to its maximum $H^{\rm K}_{\rm max}$ at $v=2v_1$. Beyond $2v_1$ the null energy condition holds, and the Hubble rate decreases as in the classical theory. Because of this violation, the singularity theorems which assume the null energy condition do not apply.

As the universe expands away from $S_1$, the equation of state $w$ increases from large negative values, passes through $w=-1$ at $v=2v_1$ where the density is maximum, and approaches the stiff fluid value $w=1$ at large volume. The expansion is accelerating as long as $w<-1/3$, which holds up to about $2.4\,v_1$. The large values of $|w|$ near $S_1$ arise because the density vanishes faster than the pressure. They do not signal a curvature singularity, since the density and the pressure both stay finite. The other static states behave in the same way when they are approached from larger volume, where the scalar field resembles a phantom fluid. When they are approached from smaller volume $w$ is instead large and positive, as for an ekpyrotic fluid~\cite{Khoury:2001wf,Steinhardt:2001st}.

The static states were found in Ref.~\cite{Hossain:2009ru} in the limit of vanishing spread in the momentum. For Gaussian states of finite width, the universe was found there to be effectively de Sitter as $t\to-\infty$, and it is then past incomplete by the Borde-Guth-Vilenkin theorem \cite{Borde:2001nh}. In the effective description used here there is no de Sitter epoch. The Hubble rate tends to zero in the past, so that its average is not positive and the theorem does not apply. Moreover, the scale factor never falls below its value at $S_1$, and the solution extends to $t\to-\infty$. The proper time of massive particles and the affine parameter of light rays are therefore unbounded in the past, and the solution is geodesically complete. The largest static states also lie at macroscopic volume, where the effective description is assumed to hold.

\subsection{Numerical Analysis of the Emergent Universe}
\label{sec:numeps0}

\begin{figure*}[t]
\centering
\begin{minipage}[t]{0.48\textwidth}
\centering
\includegraphics[width=\linewidth]{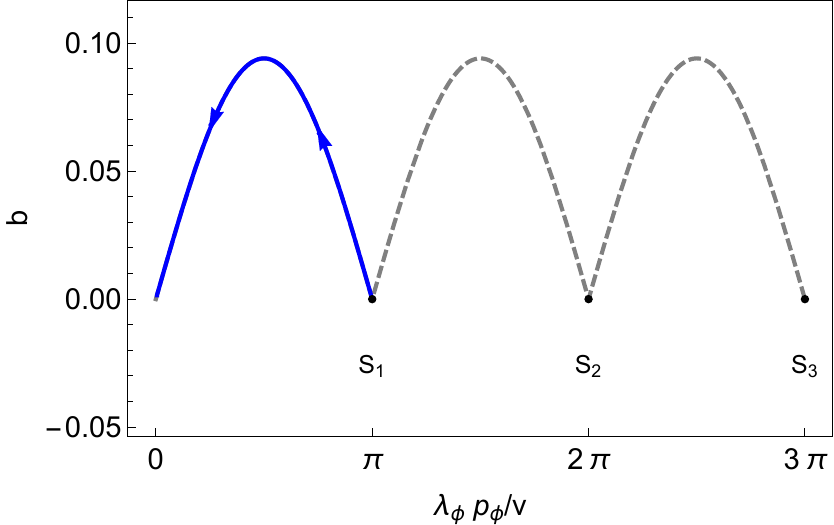}
\end{minipage}\hfill
\begin{minipage}[t]{0.48\textwidth}
\centering
\includegraphics[width=\linewidth]{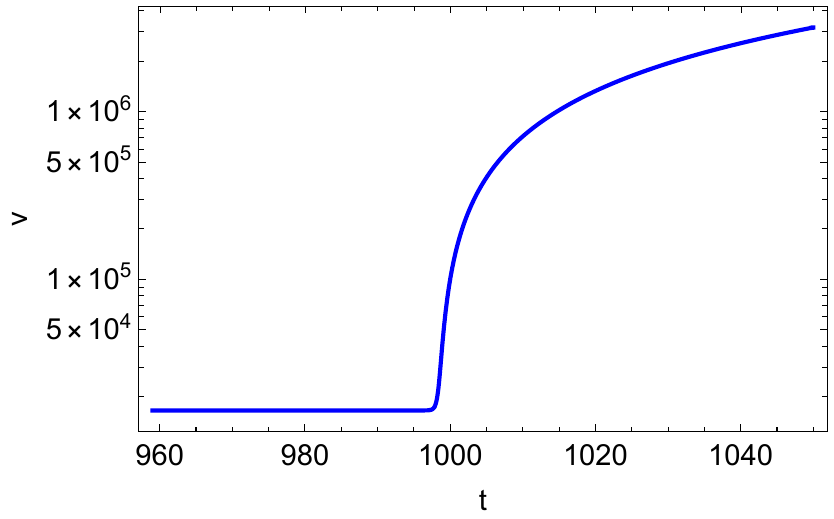}
\end{minipage}

\vspace{8pt}
\begin{minipage}[t]{0.48\textwidth}
\centering
\includegraphics[width=\linewidth]{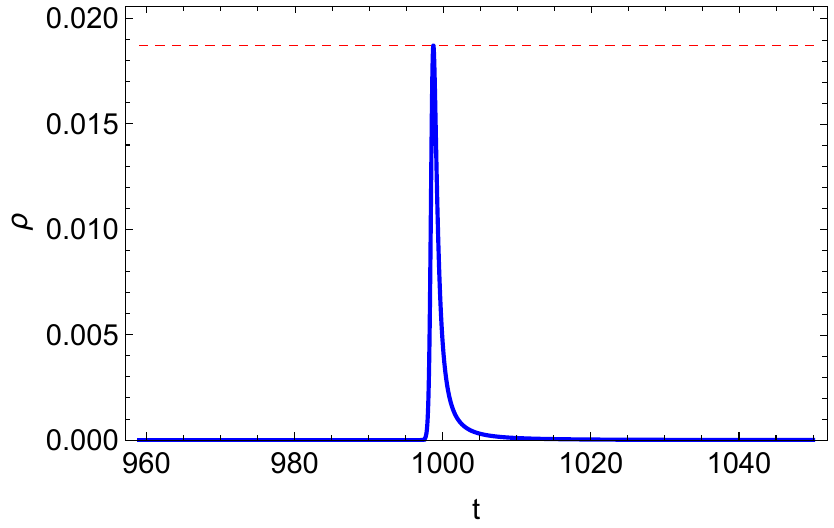}
\end{minipage}\hfill
\begin{minipage}[t]{0.48\textwidth}
\centering
\includegraphics[width=\linewidth]{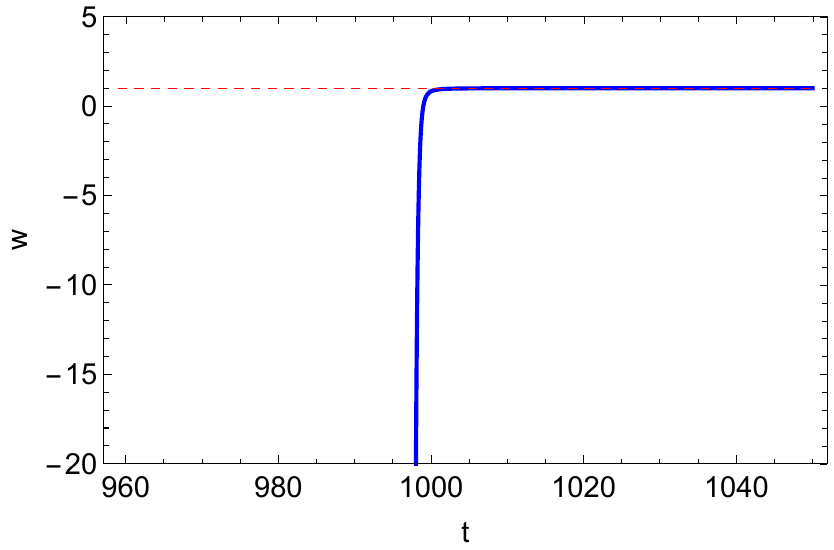}
\end{minipage}
\caption{Massless scalar field with polymerized matter and classical gravity,  with $\lambda_\phi$ equal to the area gap $\Delta$, $p_\phi = 10^4$ and $v = 10^5$ at $t = 1000$, and the scalar field as the only source of energy. The solution tends to the static state $S_1$ as $t \to -\infty$, and on the plateau the volume is too close to $v_1 = \lambda_\phi p_\phi/\pi$ for the difference to be seen. The upper left panel shows the phase portrait, with the arrows giving the direction of time, the black dots the static states and the dashed gray arches the other links of the sequence \eqref{eq:chain}. The volume increases toward the left in this panel. The upper right panel shows the volume on a logarithmic axis, the lower left panel the energy density with the kinetic ceiling $\rho^{\rm K}_{\rm max}$ (red dashed line), and the lower right panel the equation of state with the stiff fluid value $w=1$ (dashed line).}
\label{fig:cl_eps0}
\end{figure*}

\begin{figure}[tbh!]
\centering
\includegraphics[height=0.30\textwidth]{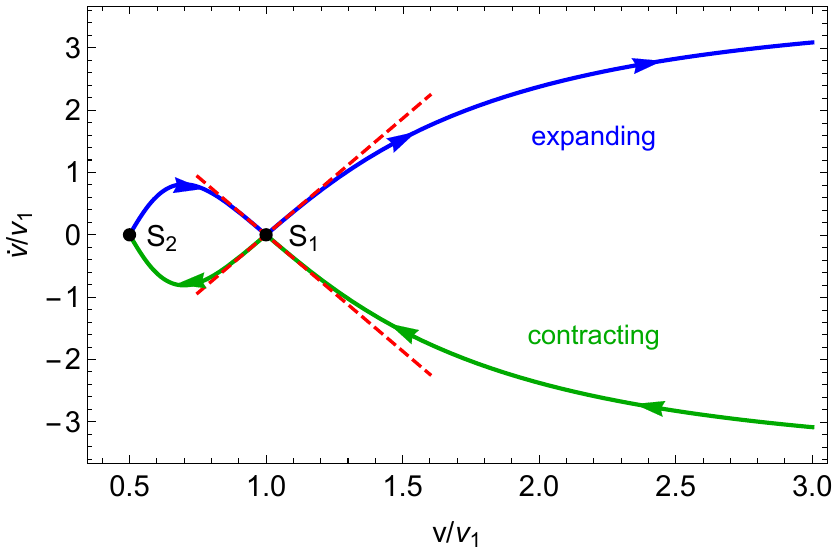}
\hfill
\includegraphics[height=0.30\textwidth]{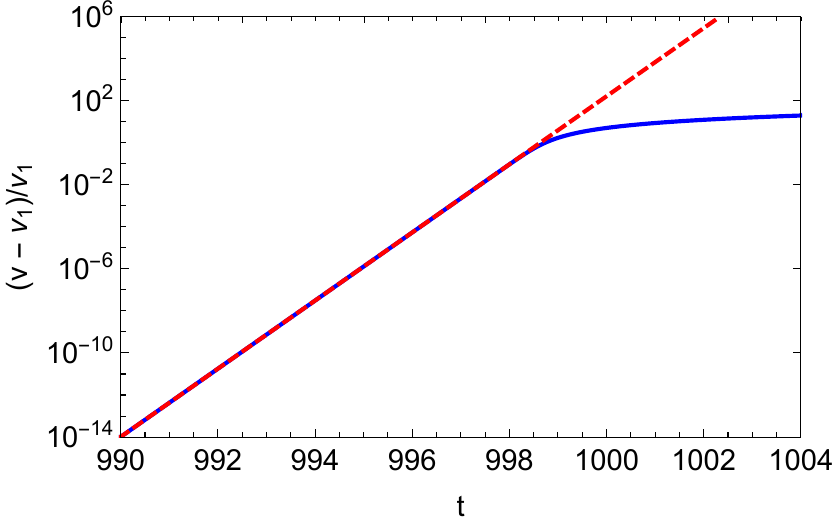}
\caption{Approach to the static state $S_1$ for the parameters of Fig.~\ref{fig:cl_eps0}. The left panel shows the rate of change of the volume against the volume, both in units of $v_1$, for the expanding (blue) and contracting (green) branches. The arrows give the direction of time, the black dots are the static states $S_1$ and $S_2$, and the red dashed lines have slopes $\pm\mu_1$. The right panel shows the relative distance of the volume from $v_1$ on a logarithmic axis for the expanding solution (blue), together with the exponential growth at the rate $\mu_1$ (red dashed line).}
\label{fig:speedgap}
\end{figure}

 We integrate Hamilton's equations for the Hamiltonian of Eq.~\eqref{eq:Hunpoly} with $G=1$, $\gamma=0.2375$, and the matter scale equal to the area gap, $\lambda_\phi=\Delta=4\sqrt3\pi\gamma\simeq5.17$. The scales of the previous subsections then take the values $\rho^{\rm K}_{\rm max}\simeq0.0187$, $H^{\rm K}_{\rm max}\simeq0.396$ and $\gamma H^{\rm K}_{\rm max}\simeq0.094$, and the growth rate of a displacement from $S_1$ is $\mu_1\simeq3.73$ in Planck units. The initial data are imposed on the expanding branch at $t_0=1000$ with
\begin{equation}
p_\phi=10^4,\qquad v_0=10^5,
\label{eq:initcl}
\end{equation}
and $b_0$ is fixed by the constraint. Hence $v_1 = \lambda_\phi p_\phi/\pi \simeq 1.65\times 10^4$. We use arbitrary precision arithmetic, such that the constraint is satisfied far more accurately than any perturbation studied below. This is important near a static state, where a small numerical error in the constraint acts like an additional energy and, depending on its sign, can take the solution across $v_1$ in a finite time. 
The numerical solution is shown in Fig.~\ref{fig:cl_eps0}, and its approach to $S_1$ is shown in more detail in Fig.~\ref{fig:speedgap}.

The upper left panel of Fig.~\ref{fig:cl_eps0} shows the phase portrait, with $\lambda_\phi p_\phi/v$ on the horizontal axis and $b$ on the vertical axis, so that the volume increases toward the left and large volume is at the origin. Each arch is an expanding orbit of the sequence \eqref{eq:chain}, and the contracting orbits, which have $b<0$, are not drawn. The black dots are $S_1$, $S_2$ and $S_3$, at $\lambda_\phi p_\phi/v = \pi$, $2\pi$ and $3\pi$, and the arrows give the direction of time. The solid orbit is the numerical solution. It is close to $S_1$ in the distant past, rises to its maximum $b = \gamma H^{\rm K}_{\rm max} \simeq 0.094$ at $\lambda_\phi p_\phi/v = \pi/2$, which is $v = 2v_1$, and descends to the origin. The dashed gray arches are the other links of the sequence, which this orbit does not visit.

In the upper right panel the volume appears to be constant at $v_1 \simeq 1.65\times 10^4$ until about $t = 998$. The universe is expanding also on this plateau, but its volume is so close to $v_1$ that the expansion becomes visible only near $t = 998$. This is the loitering phase described in Sec. I. The volume then rises steeply, passes through $10^5$ at $t_0 = 1000$, and approaches the behavior of the classical stiff fluid. In the lower left panel the density is invisible on the plateau. It then rises to a single peak that touches the kinetic ceiling $\rho^{\rm K}_{\rm max} \simeq 0.0187$, the red dashed line, at $v = 2v_1 \simeq 3.3\times 10^4$, never exceeds it, and falls as in the classical stiff fluid. In the lower right panel the equation of state is very negative on the plateau, far below the lower edge of the panel, and the curve enters the panel from below near $t = 998$. It passes through $w=-1$ at the density peak and settles at the stiff fluid value $w=1$, the dashed line. The part of the curve with $w<-1$ lies in the band where the null energy condition is violated. The volume never falls below $v_1$, and the singularity is avoided.

The plateau in Fig.~\ref{fig:cl_eps0} can give the impression that the universe is at rest at $S_1$ and starts to expand near $t = 998$. This would contradict Eq.~\eqref{eq:timebound}, which does not allow the universe to leave $S_1$ at any finite time. On the scale of Fig.~\ref{fig:cl_eps0} one cannot distinguish a universe at $S_1$ from a universe which is only very close to it. We therefore look at the neighborhood of $S_1$ more closely in Fig.~\ref{fig:speedgap}. The left panel shows the reason the static state is not reached. It shows $\dot v$ against $v$ for the expanding and the contracting branches. Close to $S_1$ the curves follow the dashed lines of slope $\pm\mu_1$, so that the speed decreases in proportion to the distance from $v_1$. A universe contracting from large volume slows down as it comes closer to $S_1$, and the remaining distance decreases by the same factor in each equal interval of time, so that it never becomes zero. The same is true for the expanding universe with $v > v_1$ when it is followed backward in time.

The right panel shows the result for the solution of Fig.~\ref{fig:cl_eps0}. The relative distance $(v-v_1)/v_1$ is a straight line on the logarithmic axis throughout the plateau shown, with the slope given by $\mu_1$. The universe is thus expanding on the plateau, and nothing special happens at $t = 998$. This is only the time when the distance becomes large enough to be seen in Fig.~\ref{fig:cl_eps0}. Backward in time the distance decreases by a factor of ten in every $\ln 10/\mu_1 \simeq 0.62$ time units. It is about $10^{-2}$ at $t \simeq 997.4$ and about $10^{-14}$ at $t = 990$, and it does not become zero at any earlier time.

Figure~\ref{fig:speedgap} also shows how delicate this past is. Close to $S_1$ the energy density of the scalar field is proportional to the square of the distance from $v_1$, and at $t = 990$ it is only about $2 \times 10^{-29}$ in Planck units. The emergent past requires that no other energy is present even at this level, and this requirement becomes stronger at earlier times. Any other energy density which does not vanish at $v_1$, however small, will at some point be larger than that of the scalar field. The speed then no longer vanishes at $S_1$ in the way shown in the left panel. The universe may cross $v_1$ and continue on the other side, or it may turn around before reaching it. Which of these happens, and what remains of the emergent universe, is the subject of the next section.

\section{Instability of the emergent universe}
\label{sec:dust}

The emergent universe of Sec.~III is an exact solution when the scalar field is the only source of energy. We have seen that its energy density becomes arbitrarily small in the past, so that even a very small additional energy cannot be neglected there. Since $S_1$ is unstable, the effect of this energy does not remain small. In this section we determine what such a fluctuation does to the past of the universe. 
We model the fluctuation by the simplest component, pressureless dust, whose energy in the fiducial cell is constant and can have either sign. This sign decides the past of the universe. If the energy is positive, the universe passes through the whole sequence of static states in a loitering passage. If the energy is negative, a contracting universe is reflected near $S_1$ and expands again in a loitering bounce. The size of the energy affects the time spent near a static state only logarithmically. We present these results through numerical solutions with the initial data of Sec.~III\,C.

\subsection{A constant offset in the constraint}
\label{sec:dustsetup}

The instability of the static states found in Sec.~\ref{sec:static} says that a displacement grows as $e^{\mu_nt}$, but it does not say what this growth does to the past of the universe. To answer this we add a second component with a constant energy $E$ in the fiducial cell. Its energy density is $E/v$ and its pressure vanishes, so it behaves as dust. The constraint of Eq.~\eqref{eq:Hunpoly} then becomes $\mathcal{H}+E\approx0$. We define $\epsilon\equiv-E$, such that
\begin{equation}
-\frac{3vb^2}{8\pi G\gamma^2}+\frac{v}{2\lambda_\phi^2}\sin^2q=\epsilon .
\label{eq:Hdust}
\end{equation}
Since $E$ does not depend on $v$ or $b$, it does not contribute to Hamilton's equations for these variables, and only the value of the constraint changes. In Eq.~\eqref{eq:eomunpoly1}, where the constraint was used to simplify $\dot b$, the density $\rho$ is now replaced by the total density $\rho-\epsilon/v$.
With $b=\gamma H$ the Friedmann equation reads
\begin{equation}
H^2=\frac{8\pi G}{3}\left(\rho-\frac{\epsilon}{v}\right).
\label{eq:Heps}
\end{equation}
For $\epsilon=0$ this is Eq.~\eqref{eq:Friedmann0}. 
The offset contributes $-\epsilon/v$ to the total energy density, so that it competes with the scalar field only where the density of the latter is small. There its sign becomes important. For $\epsilon>0$ the energy is negative, and this is not an ordinary matter component. We do not claim that it is realized in this model. We include it because the response of a static state depends on the sign of the perturbation, and both signs are needed to see the complete set of outcomes.

In all numerical solutions $|\epsilon|=10^{-8}$. Away from the static states the offset is negligible, because the other terms of Eq.~\eqref{eq:Hdust} are of order $v\rho$, which is about $5\times10^{2}$ at $t_0$. Near a static state these terms become exponentially small, and then the offset decides the outcome. A numerical integration conserves the constraint only to finite accuracy, and a drift of the constraint acts like an offset of arbitrary sign. Since the outcome depends on the sign, as we show below, the drift must stay far below $|\epsilon|$ along every run, and we use arbitrary precision arithmetic for this reason. 

The offset need not come from dust. Near a static state the energy density of the scalar field is exponentially small, so that any small perturbation with a nonzero energy density at $v_n$ dominates there. For such a perturbation $-\epsilon/v_n$ is replaced by its energy density at $v_n$, and the sign of this density decides the outcome in the way described below.

\subsection{Response of a static state}
\label{sec:near}

We now describe the way a static state responds to the offset. The static states are no longer solutions when $\epsilon\neq0$. At $v_n$ the Friedmann equation~\eqref{eq:Heps} gives $H^2=(8\pi G/3)(-\epsilon/v_n)$, which does not vanish. The exact static states are replaced by quasi-static states, with an almost vanishing energy density and Hubble rate and a slowly varying volume, and the sign of $\epsilon$ decides what happens there. For $\epsilon<0$ the Hubble rate at $v_n$ is nonzero. As a result the universe crosses $v_n$ with a small but nonzero $b$ and keeps its direction of motion. An expanding universe that crosses $S_n$ moves from the regime of large positive $w$ to that of large negative $w$ of Sec.~\ref{sec:exact}. At the crossing $w$ diverges, because the energy density of the scalar field vanishes faster than its pressure. This is no singularity, since both stay finite.
 For $\epsilon>0$ the right hand side is negative, which is not allowed, so the universe cannot reach $v_n$. Rather, a contracting universe approaches $S_n$ from larger volume and reaches $H=0$ just short of it. 
It then turns around and expands close to the orbit that tends to $S_n$ in the infinite past when $\epsilon=0$. This is a bounce with classical gravity. The total energy density vanishes at the bounce, where the density of the scalar field is approximately $\epsilon/v_n$ and is cancelled by the negative energy of the dust. The universe can turn around there because it lies in the band of null energy violation of Sec.~III~B, in which the Hubble rate grows with time. An expanding universe that approaches $S_n$ from smaller volume also turns around, since the null energy condition holds there and the Hubble rate decreases. A universe between $v_{n+1}$ and $v_n$ is then reflected at both ends and oscillates between them.

\textcolor{black}{In both cases the time spent near $S_n$ is finite. Close to $S_n$ the energy density of the scalar field is $\rho\simeq(q-n\pi)^2/(2\lambda_\phi^2)$. It becomes equal to $|\varepsilon|/v_n$ at the distance
\begin{equation}
|q-n\pi|\simeq\lambda_\phi\sqrt{\frac{2|\varepsilon|}{v_n}}=\left(\frac{|\varepsilon|}{\rho^{\rm K}_{\max}v_n}\right)^{1/2}.  \label{eq:closest}
\end{equation}
For $\varepsilon>0$ this is the distance at which the universe turns around. For $\varepsilon<0$ the universe crosses $v_n$, and this is the distance below which the offset dominates. The approach and the departure each take a time $1/\mu_n$ multiplied by the logarithm of the inverse of this distance. The two together give
\begin{equation}
\Delta t_n\simeq\frac{1}{\mu_n}\ln\frac{\rho^{\rm K}_{\max}v_n}{|\varepsilon|}+O\!\left(\frac{1}{\mu_n}\right). \label{eq:linger}
\end{equation}
The logarithm is characteristic of a passage close to an unstable static state. The time diverges as $\varepsilon\to0$, as it must, because for $\varepsilon=0$ a static state is approached only in infinite time. However, the divergence is very slow. For $n=1$ each decrease of $|\varepsilon|$ by a factor of ten lengthens the phase by only $\ln10/\mu_1\simeq0.6$ time units. For $|\varepsilon|=10^{-8}$ the leading term is about 6.5 time units. Thus the size of the offset affects the duration only weakly, while its sign decides the outcome.}

Since $\epsilon$ is constant, its sign is the same at every static state. For $\epsilon<0$ the universe crosses every static state it meets, and for $\epsilon>0$ it is reflected before it reaches any of them. Thus a constant offset cannot produce a history that crosses some static states and is reflected at another one. 
\textcolor{black}{In our numerical solutions such a history would therefore signal a drift of the constraint across zero. The situation is different for a fluctuation whose energy changes sign during the evolution. The sign at each static state then decides whether the universe passes it or turns around. A contracting universe can pass some of the static states and turn around at a later one. We do not study the dynamics of such fluctuations here, but a simple estimate shows what one can expect.}

Suppose that the fluctuation remains small and that its energy is positive or negative with equal probability at each static state, independently of the earlier ones. After each encounter the universe then moves to the next larger or the next smaller static state with equal probability, which is a symmetric random walk on the sequence of static states. Let $h_k$ be the probability that a universe at $S_k$ reaches $S_n$ before it returns to large volume. It satisfies $h_k=(h_{k-1}+h_{k+1})/2$ with $h_0=0$ and $h_n=1$, where $k=0$ stands for large volume, and the solution is $h_k=k/n$. A universe contracting from large volume first meets $S_1$, so it reaches $S_n$ with probability $1/n=v_n/v_1$. If the sequence is taken to be unlimited, this probability tends to zero as $n\to\infty$, and the universe returns to large volume with probability one. The average number of encounters before it either returns or reaches $S_n$ is $n-1$, which grows without limit with $n$.

\subsection{Numerical Analysis of the Loitering Passage}
\label{sec:numepsneg}

\begin{figure*}[t]
\centering
\begin{minipage}[t]{0.94\textwidth}
\centering
\includegraphics[width=\linewidth]{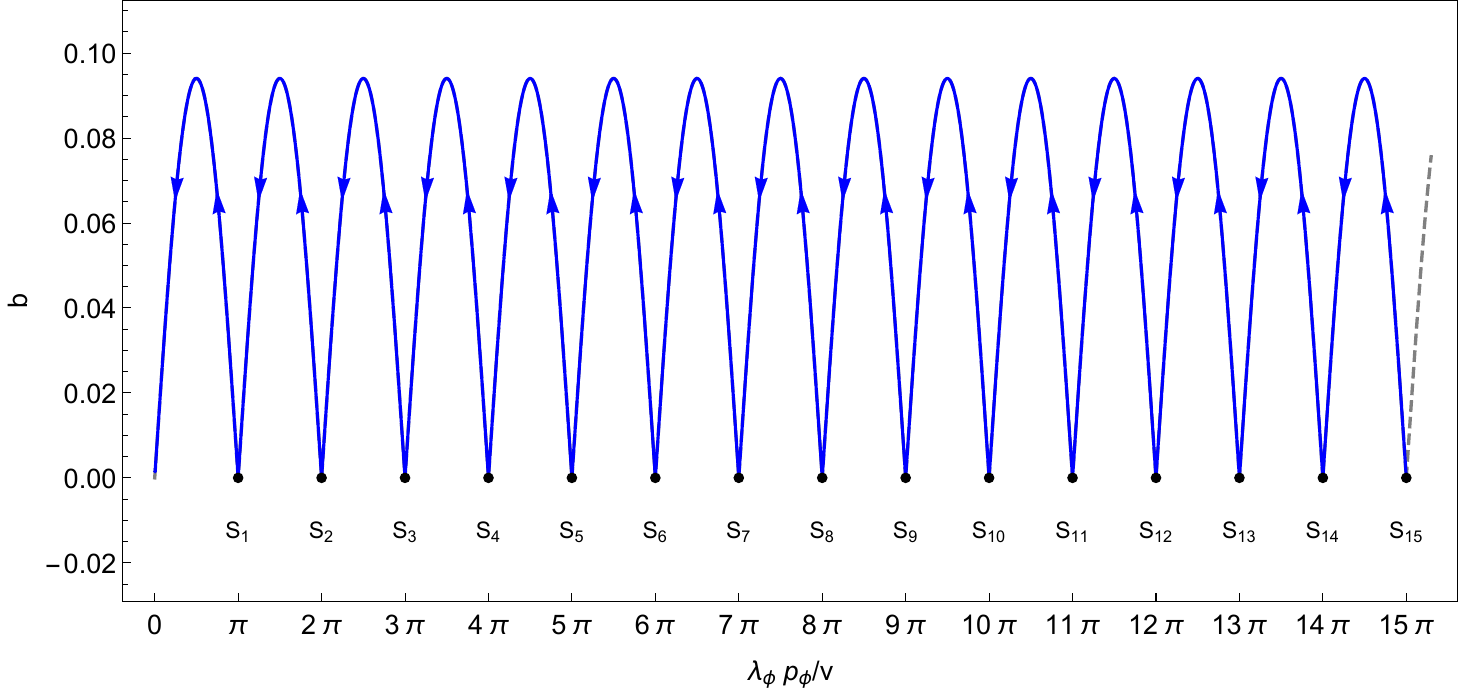}
\end{minipage}

\vspace{8pt}
\begin{minipage}[t]{0.52\textwidth}
\centering
\includegraphics[width=\linewidth]{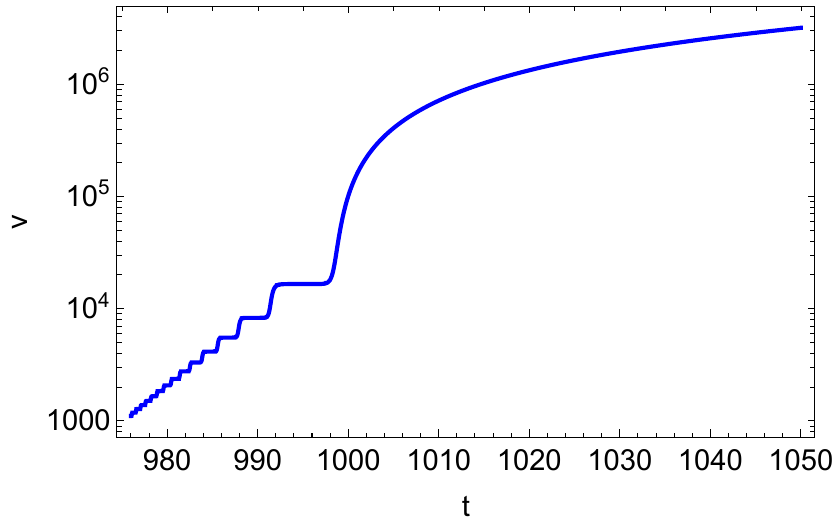}
\end{minipage}
\caption{The same system as in Fig.~\ref{fig:cl_eps0} with a positive energy offset (dust), $\epsilon=-10^{-8}$, and the same initial data. The upper panel shows the phase portrait, with the arrows giving the direction of time, the black dots the static states $S_1$ to $S_{15}$ and the dashed gray curve the next arch, which the run does not reach. The orbit follows the sequence~\eqref{eq:chain} through fifteen nearly identical arches, with $b$ small but nonzero at each static state. The lower panel shows the volume on a logarithmic axis, a staircase with a plateau at each $v_n=v_1/n$.}
\label{fig:cl_epsneg}
\end{figure*}

We first consider dust with positive energy, $\epsilon=-10^{-8}$, with the initial data of Eq.~\eqref{eq:initcl}. The solution is shown in Fig.~\ref{fig:cl_epsneg}, with the phase portrait in the upper panel and the volume in the lower panel. 
In the upper panel the volume increases toward the left. The panel shows fifteen nearly identical arches, each of height $\gamma H^{\rm K}_{\rm max}\simeq0.094$, with the static states $S_1$ to $S_{15}$ on $b=0$ and the arrows pointing toward larger volume. The orbit follows the sequence of Eq.~\eqref{eq:chain}, and every arch is one link of it. Without the offset each link takes an infinite time, and no orbit continues from one link to the next. With the offset the orbit passes every static state, because $b$ does not vanish there. Its value at $S_1$ is about $5\times10^{-7}$, which is far too small to be seen on the scale of the panel.

In the lower panel  the volume rises in a staircase from about $1.1\times10^3$, the volume $v_{15}=v_1/15$ of the first plateau, to the last plateau at $v_1\simeq1.65\times10^4$. Each tread is a loitering phase near one $v_n$, and each riser is the traversal of one arch. The plateaus lengthen as $n$ decreases, so the plateau at $S_1$ is the longest and those at large $n$ are short and crowded at the left of the panel. After the last plateau the universe leaves $S_1$ and rises through $10^5$ at $t_0=1000$. It then follows the same growth as in Fig.~\ref{fig:cl_eps0}, since the offset is negligible at large volume. We do not show the energy density and the equation of state for this case. The energy density of the scalar field falls to zero at each crossing of $S_n$ and makes one excursion to $\rho^{\rm K}_{\rm max}$ between two crossings, which gives fifteen peaks, one per arch.

\textcolor{black}{Without the offset the universe is always larger than $v_1$, and it tends to $S_1$ as $t\to-\infty$. With a positive energy it crosses $v_1$ at a finite time. Its past then continues through $S_2$, $S_3$ and every higher static state toward smaller volume.} This is a loitering passage, and it shows that the emergent universe is not stable against a small positive energy.

\subsection{Numerical Analysis of the Loitering Bounce}
\label{sec:numepspos}

\begin{figure*}[t]
\centering
\begin{minipage}[t]{0.48\textwidth}
\centering
\includegraphics[width=\linewidth]{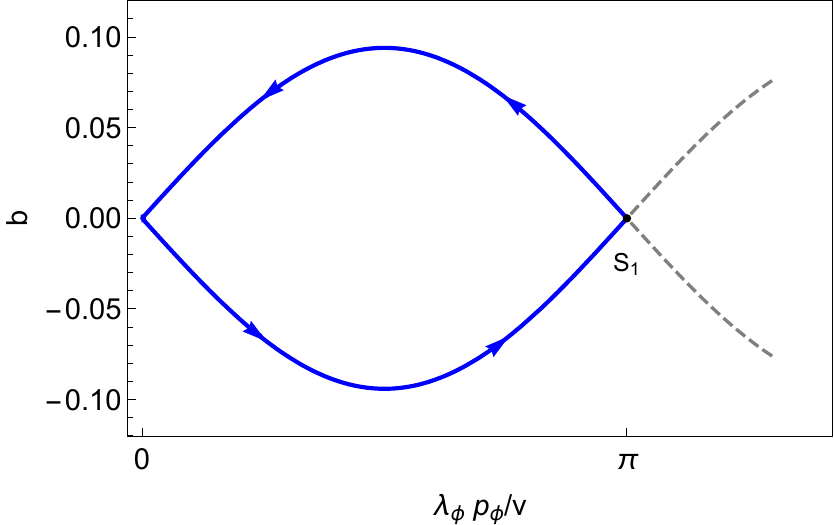}
\end{minipage}\hfill
\begin{minipage}[t]{0.48\textwidth}
\centering
\includegraphics[width=\linewidth]{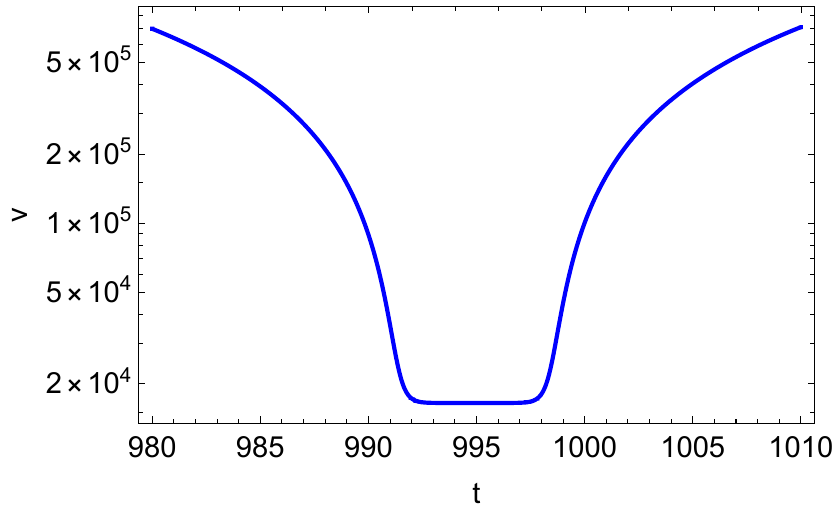}
\end{minipage}

\vspace{8pt}
\begin{minipage}[t]{0.48\textwidth}
\centering
\includegraphics[width=\linewidth]{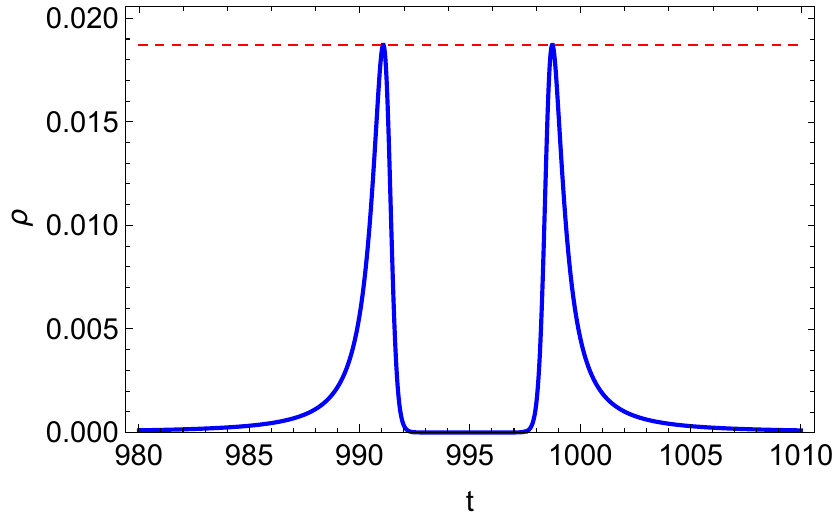}
\end{minipage}\hfill
\begin{minipage}[t]{0.48\textwidth}
\centering
\includegraphics[width=\linewidth]{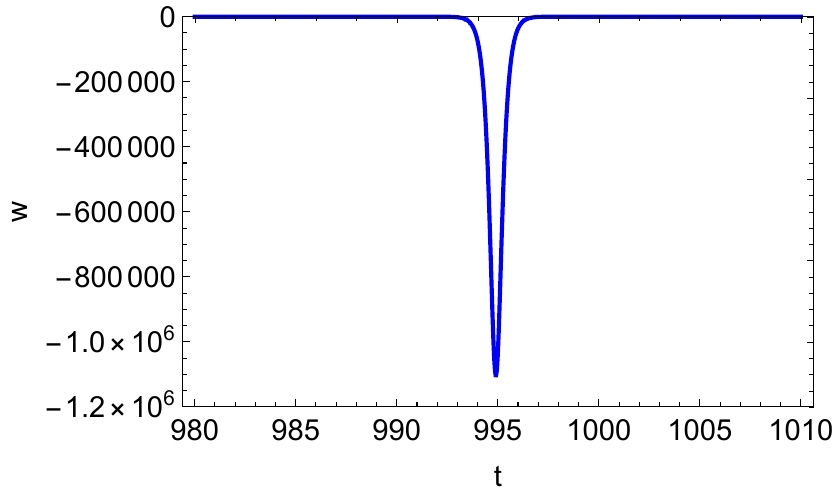}
\end{minipage}
\caption{The same system as in Fig.~\ref{fig:cl_eps0} with a negative energy offset, $\epsilon=+10^{-8}$, and the same initial data, over a shorter time window. A contracting universe loiters near $S_1$ and expands again. The upper left panel shows the phase portrait, a closed lens traversed counterclockwise, with the contracting half at $b<0$ and the dashed gray curves the orbits without the offset. The upper right panel shows the volume on a logarithmic axis, the lower left panel the energy density with two peaks at the kinetic ceiling (red dashed line), and the lower right panel the equation of state with a single deep dip at the bounce.}
\label{fig:cl_epspos}
\end{figure*}

We now consider dust with negative energy, $\epsilon=+10^{-8}$, with the same initial data and a shorter time window, $980\leq t\leq 1010$. The solution is shown in Fig.~\ref{fig:cl_epspos}, with the phase portrait in the upper left panel, the volume in the upper right panel, the energy density in the lower left panel and the equation of state in the lower right panel.

In the upper left panel we see that the orbit is a closed lens, traversed counterclockwise. The lower arc has $b<0$ and is the contracting half. The orbit runs along it toward $S_1$ and turns round just short of it, at $\lambda_\phi p_\phi/v\simeq\pi-6\times10^{-6}$. It returns along the upper arc, with $b>0$, which is very close to the orbit of Fig.~\ref{fig:cl_eps0}. The dashed gray curves are the orbits without the offset, which continue beyond $S_1$ into the next arch. At large volume the energy density $p_\phi^2/(2v^2)$ of the scalar field decays faster than the offset term $\epsilon/v$, so the Hubble rate vanishes again at $v_{\max}=p_\phi^2/(2\epsilon)\simeq5\times10^{15}$ and the universe recollapses, as a closed universe does. This recollapse is the left end of the lens, at the origin.

In the upper right panel the volume, on a logarithmic axis, decreases from several $10^5$ at $t=980$ to a flat minimum between about $t=992$ and $t=998$, and rises again to a similar value at $t=1010$. The flat bottom is the loitering phase near $S_1$. The minimum volume lies just above $v_1$, by about $0.03$ in Planck units, and the phase lasts several time units, as Eq.~\eqref{eq:linger} gives. After the flat bottom the expanding half coincides with that of Fig.~\ref{fig:cl_eps0}, since the initial data are the same.

In the lower left panel the energy density of the scalar field has two peaks at the kinetic ceiling, the red dashed line, near $t\simeq991$ and $t\simeq999$. Each occurs at $v=2v_1$, the first on the way in and the second on the way out. The second peak coincides in time with the single peak of Fig.~\ref{fig:cl_eps0}. 
Between the two peaks it falls to its minimum $\epsilon/v_1\simeq 6\times 10^{-13}$ at the bounce, where it is cancelled by the negative energy density of the dust. The bounce is therefore a low density event, made possible by the band of null energy violation and by the negative offset.

In the lower right panel the equation of state has a single deep and narrow dip near $t\simeq995$, which reaches about $-1.1\times10^{6}$. On this scale the rest of the curve cannot be distinguished from the horizontal axis. The dip is deep because the energy density at the bounce is set by $\epsilon$ and is tiny, while the pressure falls more slowly with $\epsilon$. 
From Eq.~\eqref{eq:w}, near $S_1$ one has $w\simeq -2\pi/(\pi-q)$, so that the depth grows as $|\epsilon|^{-1/2}$. The dip marks no curvature singularity, since the energy density and the pressure stay finite. The emergent universe has been replaced by a loitering bounce. \textcolor{black}{Note that the recollapse at $v_{\rm max}$ is not a property of the loitering bounce. It occurs because the energy of the dust is constant, so that its density decreases more slowly than that of the scalar field. If the fluctuation dies off, such that its density decreases faster than $v^{-2}$ at large volume, there is no recollapse and the universe expands forever after the bounce.}

We now summarize the main results of this section. The three numerical solutions with classical gravity are organized by one sequence of static states. Without the offset the orbit lies on the last link of the sequence and tends to $S_1$ only in the infinite past. With a positive energy it follows all the links and passes each static state in finite time. With a negative energy it is reflected near $S_1$, and expands again. For dust the macroscopic orbit also closes on itself, with a recollapse at the very large volume $p_\phi^2/(2\varepsilon)$.
 The three expanding branches agree beyond the last plateau over the range of the numerical solutions and differ only close to the static states, where the offset matters. This is why an offset as small as $10^{-8}$ separates the histories. For positive energy the passage continues toward ever smaller volume. Below $v\simeq|\epsilon|/\rho_{\rm max}^{\rm K}\simeq 5\times 10^{-7}$ the energy density of the dust exceeds the largest energy density of the scalar field, and the effective equations reduce to those of classical dust, with a big bang singularity. This volume is far below the Planck volume, where the effective description is not expected to hold. What the solutions establish is that polymer matter with classical gravity gives no resolution at macroscopic volume when the energy of the fluctuation is positive, which is the ordinary case. One may ask whether the singularity is moved to the infinite past, since a static state is approached only in infinite time. This is not the case. The infinite time belongs only to the solution without the offset. With a positive energy each static state is passed in a finite time, which becomes shorter for larger $n$. Eventually the dust dominates, and the solution reaches $v=0$ in a finite time. If the effective equations are formally extended to this regime, the singularity in the solution of Fig.~\ref{fig:cl_epsneg} lies only about $10^2$ Planck times before the crossing of $S_1$.

The loitering bounce, on the other hand, is non-singular. The volume stays above $v_1$ and the energy density stays below the kinetic ceiling, without any role of quantum geometry. However, it requires a negative energy. For the macroscopic universe with classical gravity, the singularity is thus resolved for $\varepsilon\geq0$ and not for $\varepsilon<0$. Since an arbitrarily small positive energy changes the outcome, matter polymerization alone does not give a robust resolution. In the next sections we examine whether quantum geometry changes this conclusion.

\section{Massless scalar field with polymerized gravity}
\label{sec:polygrav}

In Secs.~\ref{sec:classical} and~\ref{sec:dust} the static states and the loitering solutions arose entirely from the polymerization of matter. It might appear that once geometry is polymerized, a contracting universe will bounce at the LQC density and the static states will no longer be relevant. This would be the case if the scalar could always supply the density needed for the geometric bounce. But its density is bounded independently of geometry, and it is not clear that the orbit from large volume reaches the geometric bound before it encounters a static state. We first examine this issue without dust, so that the comparison with the emergent solution of Sec.~\ref{sec:classical} can be made on the constraint surface with $\epsilon=0$.

We vary the matter scale at fixed gravitational scale, and thus follow the line $\varepsilon=0$ of Fig.~\ref{fig:phase} through the three regimes of $\xi$. The difference between them is not merely a change of the bounce volume. At the area gap the universe still has an emergent past at vanishing density. At the Planck area it bounces at the LQC density. Between the two there is an emergent solution at the largest density allowed by the theory. We first explain the change in the constraint surface and then follow the solutions in proper time.

\subsection{Competition of the two density bounds on the constraint surface}
\label{sec:pg_surface}

On the constraint surface the same density is given by $\rho^{\rm K}_{\rm max}\sin^2q$ and $\rho^{\rm LQC}_{\rm max}\sin^2(\lambda b)$, with $q=\lambda_\phi p_\phi/v$. Equation~\eqref{eq:anglerel} equates the two, so that $\sin^2(\lambda b)=\xi\sin^2q$. 
As the universe contracts from large volume, $q$ increases from zero. The first kinetic maximum is at $q=\pi/2$, while the geometric turning point is at $|\lambda b|=\pi/2$. If $\xi<1$, the orbit can reach the kinetic maximum without reaching the geometric bound. If $\xi>1$, the geometric bound is reached first. At equality the two conditions hold at the same point. This point is static. It is not a  bounce, although it has the same density as the standard LQC bounce.

\begin{figure*}[t]
\centering
\includegraphics[width=\textwidth]{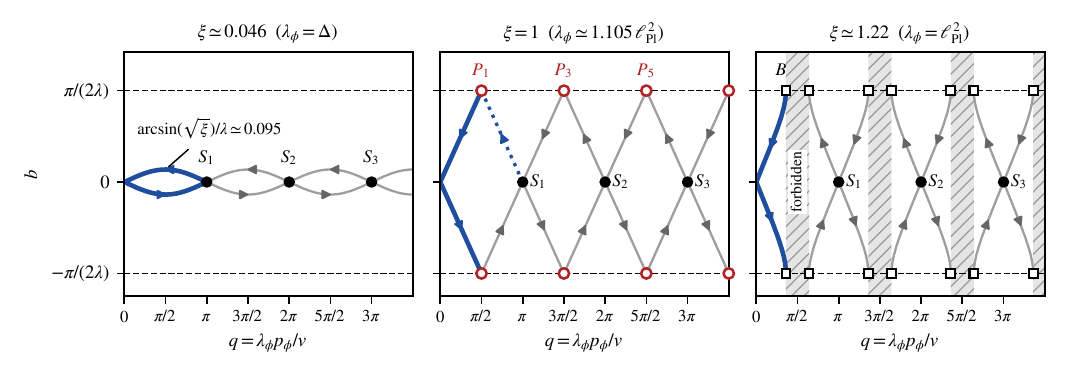}
\caption{Constraint surface in the $(q,b)$ plane at $\varepsilon=0$, where $q=\lambda_\phi p_\phi/v$. The gravitational scale is fixed by $\lambda^2=\Delta$, where $\Delta$ is the area gap. Large volume is to the left, and the arrows give the direction of time. Orbits with $b>0$ expand and orbits with $b<0$ contract. The thick curves are the orbits which reach large volume. The horizontal dashed lines are $b=\pm\pi/(2\lambda)$, where $H=0$ at the LQC density. These two lines are equivalent, since $b$ can be shifted by $\pi/\lambda$. The left  panel shows the arches for $\xi\simeq0.046$. The middle panel shows the straight segments at $\xi=1$, with the additional static states $P_k$ (open circles) and the dotted orbit from $S_1$ to $P_1$. In the left and middle panels the curves that meet at a static state are separate orbits, and each tends to it only in infinite time. The  right panel shows the separated strips for $\xi\simeq1.22$, with the forbidden bands hatched. The squares are turning points, which are reached in finite time. The orbit from large volume turns around at $B$.}
\label{fig:pg_constraint}
\end{figure*}

The left panel of Fig.~\ref{fig:pg_constraint} shows that the arches which meet at $S_n$ in classical gravity still meet at the same volumes $v_n$. Their height in $b$ is changed, but for the area gap the change from the classical value is only about $0.8\%$. As the kinetic ceiling is raised, the arch rises toward the horizontal line at the LQC bound. In the middle panel, where $\xi=1$, the arches become straight segments that meet at the $S_n$ and at the new static states $P_k$. The latter are at the locations of the former maxima of the arches. Once $\xi>1$ the continuation through those maxima would require $\sin^2(\lambda b)>1$. The right panel shows the resulting forbidden intervals, which separate the strip around $q=0$ from the strips containing the $S_n$. The $S_n$ have not been removed from the constraint surface. Rather, the contracting branch from large volume can no longer approach them. This is the change in the constraint surface that distinguishes the geometric bounce from both emergent solutions.

\subsection{Static states at vanishing density and at the LQC density}
\label{sec:pg_static}

The states $S_n$ at $q=n\pi$ remain solutions for every $\xi$. They are zeros of the scalar density and lie on the constraint at $\sin(\lambda b)=0$. The additional family occurs only if both sectors can be at a maximum of their respective density functions at the same point. This requires $\xi=1$. We denote these states by $P_k$, with $k$ odd, at $q=k\pi/2$ and $v=2\lambda_\phi p_\phi/(k\pi)$. The largest, $P_1$, lies at $2v_1$, where $v_1$ is the volume of $S_1$ at the same matter scale.

The two families have the same static geometry, with $H=\dot H=0$, but differ in their matter content. At $S_n$ the energy density vanishes, and the large values of $w$ discussed in Sec.~\ref{sec:exact} characterize the approach to the state, not an equation of state at zero density. At $P_k$ the density is $\rho^{\rm LQC}_{\rm max}$ and $\rho+P=0$, so $w=-1$ is well defined there. A positive density with this equation of state would drive exponential expansion in spatially flat classical general relativity. Here the quantum geometric term makes the Hubble rate vanish at precisely that density. The spacetime is static even though the scalar has the equation of state of a cosmological constant.\\

\noindent
{\bf Remark 1:} Neither sector by itself gives the states $P_k$. With classical gravity $H$ cannot vanish at a positive density, and with Schr\"odinger matter the massless scalar has $\rho+P=2\rho$ at the geometric bound and the universe bounces. Like the $S_n$, the states $P_k$ are unstable saddles. Near $S_n$ the growth rate is the same as with classical gravity. Near $P_k$ the constraint gives $|\lambda b|=\pi/2-|\delta|$ for a small displacement $\delta=k\pi/2-q$, and Eq.~\eqref{eq:eomcomb1} then gives a growth of $\delta$ as $e^{\nu_k t}$ on the orbits which tend to $P_k$ as $t\to-\infty$, with
$\nu_k=\frac{3k\pi}{2\gamma\lambda}$.

\subsection{Emergent universe from vanishing density for $\xi<1$}
\label{sec:pg_small}

Below the threshold, the sequence~\eqref{eq:chain} is preserved. The universe contracting from large volume approaches $S_1$ only as $t\to\infty$, and the expanding branch approaches it as $t\to-\infty$. The bound of Eq.~\eqref{eq:timebound} continues to hold, because polymerized gravity only lowers the magnitude of $H$ at a given volume. The time needed to reach $S_1$ is therefore infinite for every $\xi<1$. The difference from classical gravity can be seen directly in Eq.~\eqref{eq:FriedmannMod}. At the same volume and on the same expanding or contracting branch, the magnitude of $H$ is reduced by the factor $[1-\rho/\rho^{\rm LQC}_{\rm max}]^{1/2}$. For the area gap even the largest reduction, attained at the density maximum, is only about $2.3\%$. This comparison does not imply a small correction uniformly over the entire regime $\xi<1$. Near the threshold the correction at the maximum becomes large, though the maximum is still below the density needed for a geometric bounce.

\begin{figure*}[t]
\centering
\begin{minipage}[t]{0.48\textwidth}
\centering
\includegraphics[width=\linewidth]{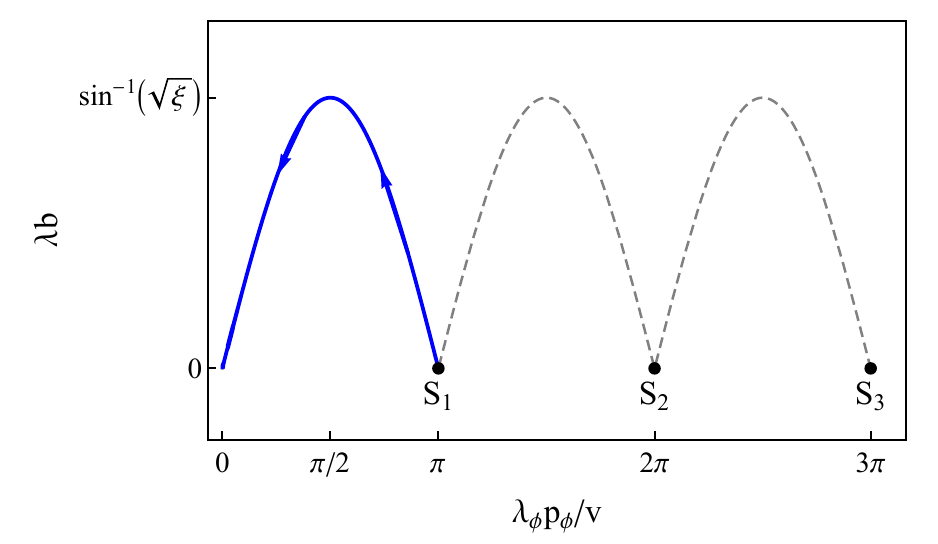}
\end{minipage}\hfill
\begin{minipage}[t]{0.48\textwidth}
\centering
\includegraphics[width=\linewidth]{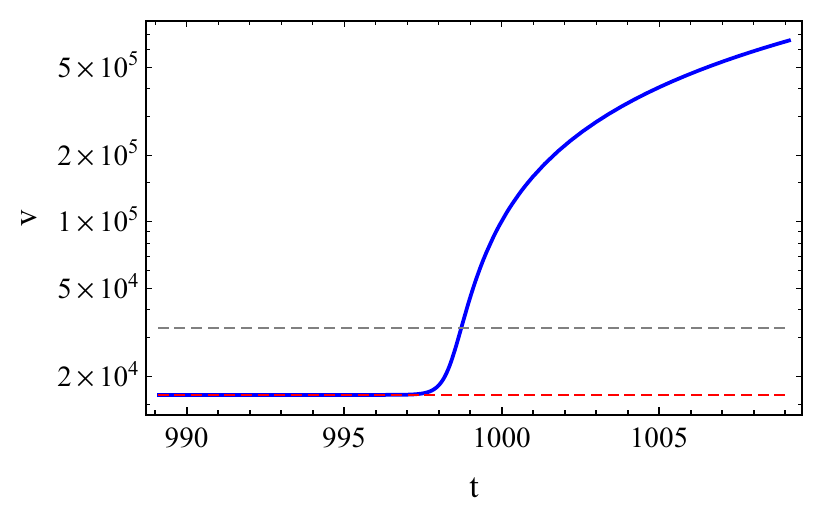}
\end{minipage}

\vspace{8pt}
\begin{minipage}[t]{0.48\textwidth}
\centering
\includegraphics[width=\linewidth]{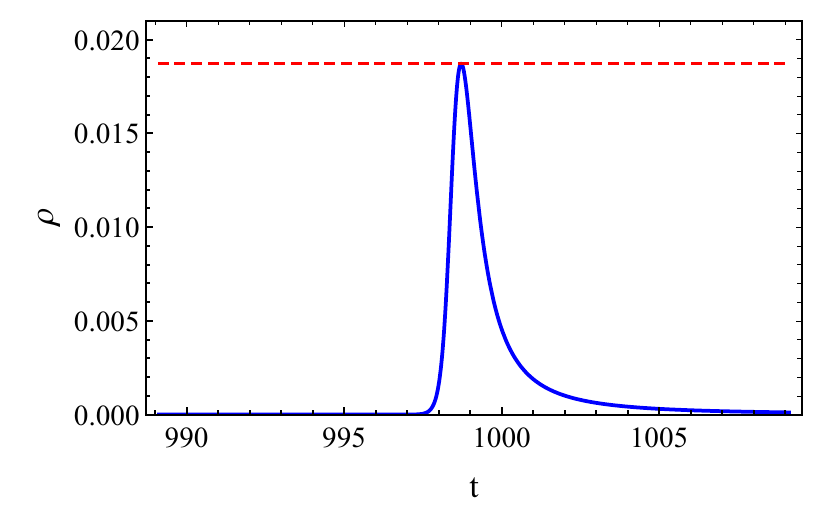}
\end{minipage}\hfill
\begin{minipage}[t]{0.48\textwidth}
\centering
\includegraphics[width=\linewidth]{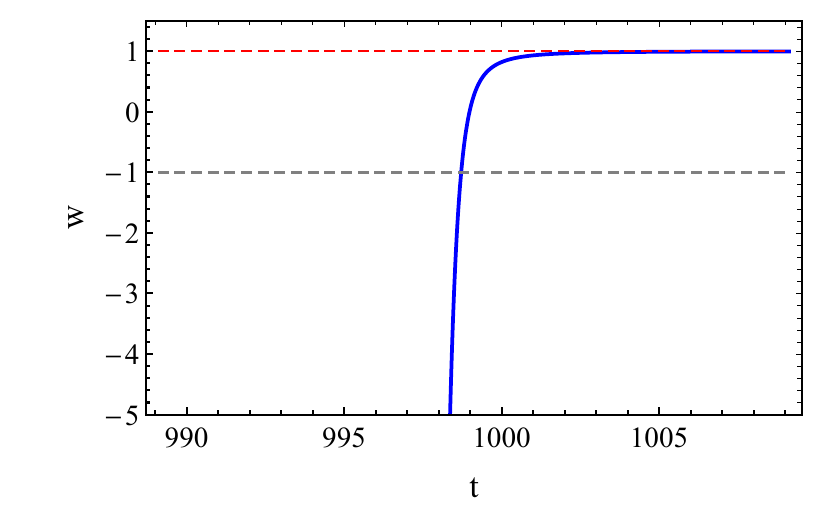}
\end{minipage}
\caption{Evolution at $\epsilon=0$ for $\lambda_\phi=\Delta$ ($\xi\simeq0.046$), with $p_\phi=10^4$ and $v=10^5$ at $t=1000$. The upper left panel shows the expanding orbit from $S_1$, with the adjacent arches dashed. The upper right panel shows the volume on a logarithmic axis, with $v_1$ and $2v_1$ marked by the red and gray dashed lines. The lower left panel shows the scalar density and its kinetic ceiling. The lower right panel shows the equation of state with reference lines at $w=1$ and $w=-1$.}
\label{fig:pg_small}
\end{figure*}

Figure~\ref{fig:pg_small} uses the same initial data as Fig.~\ref{fig:cl_eps0}, so that the comparison isolates the effect of polymerizing geometry.
In the upper left panel the orbit tends to $S_1$ in the past, reaches a maximum $\lambda b\simeq0.22$ at $q=\pi/2$ and then runs toward the origin. The dashed arches are not successive stages of this orbit. In the upper right panel the volume approaches a plateau at $v_1\simeq1.65\times10^4$ in the past, with the expansion becoming visible near $t=998$. The lower left panel shows that the density, too small to see on the plateau, rises to $0.0187$ at $v=2v_1$ before decreasing. The peak is about a factor of $22$ below the geometric bound. In the lower right panel $w$ is very negative near the plateau, passes through $-1$ where the density peaks and tends toward $1$ at large volume.

The increase of the Hubble rate as the universe expands away from $S_1$ is therefore not the onset of a geometric bounce. It takes place in the interval $v_1<v<2v_1$, where the scalar violates the null energy condition, just as in Sec.~\ref{sec:exact}. The finite lower limit of the volume is set by the static state of polymer matter, not by the LQC density. In particular, the regular past shown here belongs to the orbit that tends to the saddle in the infinite past at  $\epsilon=0$. Whether it survives the addition of dust is a separate issue, to which we return in Sec.~\ref{sec:pgo_small}.

\subsection{Emergent universe from the LQC density at $\xi=1$}
\label{sec:pg_one}

At equality the state encountered from large volume is not $S_1$. The expanding orbits in the middle panel of Fig.~\ref{fig:pg_constraint} form the sequence
\begin{equation}
\cdots\to S_2\to P_3\to S_1\to P_1\to\text{large volume}.
\label{eq:pg_chain}
\end{equation}
As in the sequence with classical gravity, each arrow is a separate orbit. A universe contracting from large volume approaches $P_1$ only in the infinite future. \textcolor{black}{This can be seen without linearization. For $\xi=1$ the constraint gives $\lambda b=q$ on the expanding orbit, so that $H=\sin(2q)/(2\gamma\lambda)$. The time needed to go backward from $q_0$ to $q$, with $q_0<q<\pi/2$, is
\begin{equation}
T=\frac{2\gamma\lambda}{3}\int_{q_0}^{q}\frac{dq'}{q'\sin 2q'}\geq\frac{1}{\nu_1}\ln\frac{\pi/2-q_0}{\pi/2-q},\qquad \nu_1=\frac{3\pi}{2\gamma\lambda}, \label{eq:P1time}
\end{equation}
where we used $\sin2q'\leq\pi-2q'$ and $q'<\pi/2$. The right hand side grows without limit as $q\to\pi/2$. The contracting orbit is the time reverse and tends to $P_1$ in the same way.} Its continuation toward $S_1$ is not a later stage of the same solution. The expanding orbit has $P_1$ in its infinite past, so the emergent volume is now $2v_1$ and not $v_1$. Although the scalar density tends to its largest possible value, the Hubble rate tends to zero and the past average expansion rate vanishes, as in Sec. III B. In this respect it is the large volume static past of Sec.~\ref{sec:classical} that is recovered, not an asymptotically de Sitter past.

The Hubble rate starts to grow by different mechanisms in the two emergent solutions. For $\xi<1$ the orbit which tends to $S_1$ in the past first traverses the interval $v_1<v<2v_1$. At $\xi=1$ the orbit which tends to $P_1$ in the past lies entirely above $2v_1$. Along the latter orbit $\rho+P$ is positive at all finite times. The Hubble rate nevertheless grows initially because the factor $1-2\rho/\rho^{\rm LQC}_{\rm max}$ in the Raychaudhuri equation is negative above half the LQC density. At $P_1$ itself $\rho+P=0$ and $\dot H=0$. It is away from the state that $\dot H$ becomes positive, without the scalar ever violating the null energy condition on this branch. Thus an emergent past and a period of increasing $H$ are common to both solutions, but the initial growth of the Hubble rate requires quantum geometry only at the threshold. \\

\noindent
{\bf Remark 2:} The density of $P_1$ is about $0.41\,\rho_{\rm Pl}$, but its volume increases with $p_\phi$ and is macroscopic in the example considered here. We use the effective description at large volume and large scalar momentum, as in the treatment of the LQC bounce~\cite{Taveras:2008ke,Diener:2014hba,Ashtekar:2006wn,Ashtekar:2011ni}. This is an assumption of our analysis and not a demonstration of the accuracy of the effective description at $P_1$ from the underlying quantum dynamics.\\

\begin{figure*}[t]
\centering
\begin{minipage}[t]{0.48\textwidth}
\centering
\includegraphics[width=\linewidth]{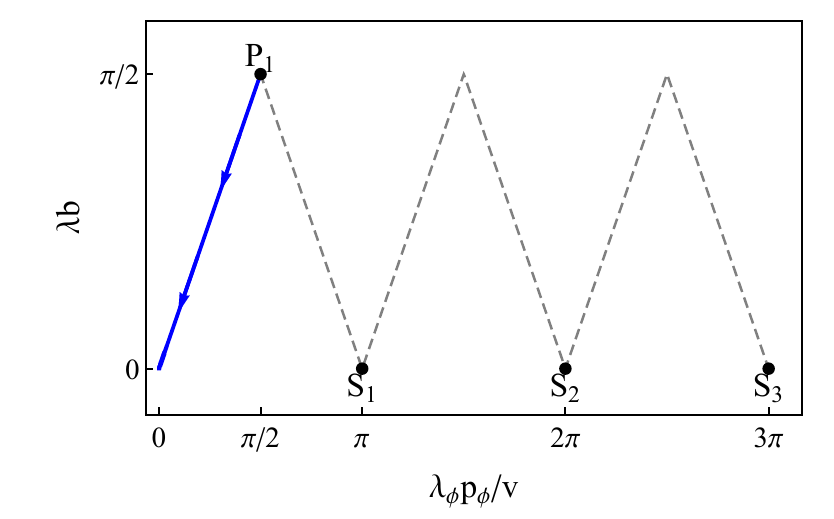}
\end{minipage}\hfill
\begin{minipage}[t]{0.48\textwidth}
\centering
\includegraphics[width=\linewidth]{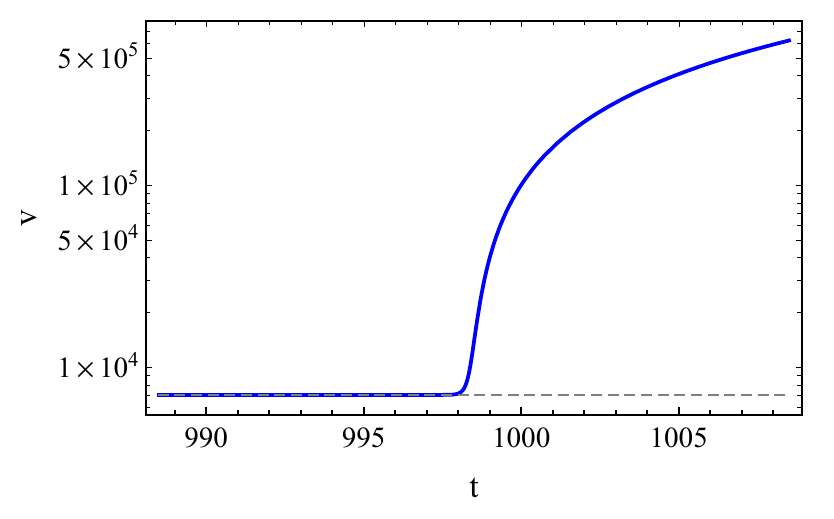}
\end{minipage}

\vspace{8pt}
\begin{minipage}[t]{0.48\textwidth}
\centering
\includegraphics[width=\linewidth]{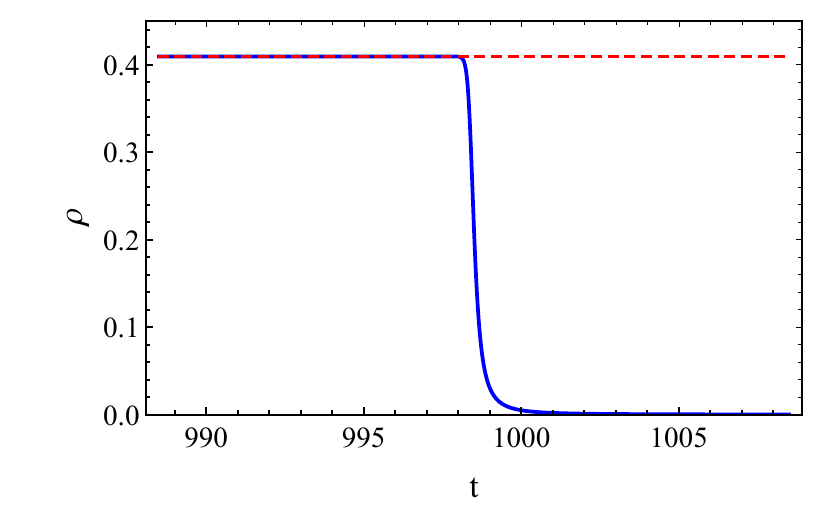}
\end{minipage}\hfill
\begin{minipage}[t]{0.48\textwidth}
\centering
\includegraphics[width=\linewidth]{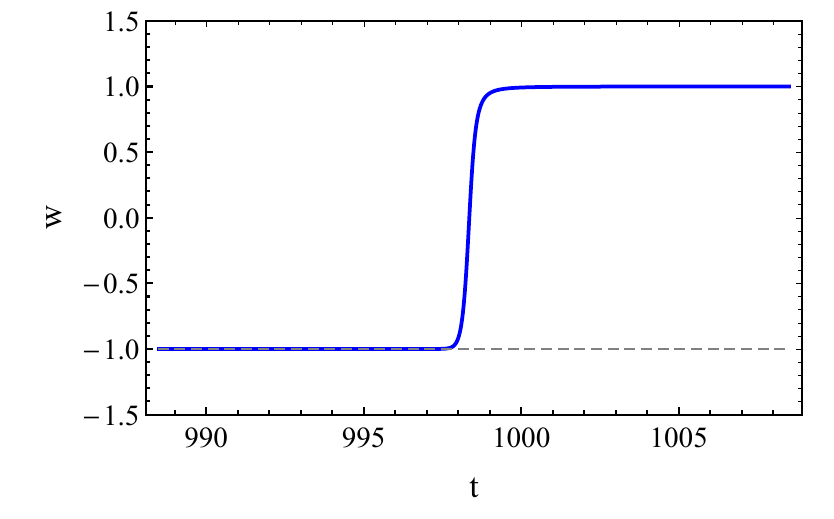}
\end{minipage}
\caption{Evolution at $\epsilon=0$ and $\xi=1$ ($\lambda_\phi\simeq 1.105\,\ell_{\rm Pl}^2$), with the same initial data as in Fig.~7. The solution approaches the static state $P_1$ as $t\to-\infty$, and on the plateau its volume is too close to $2v_1$ for the expansion to be seen. The upper left panel shows the orbit $\lambda b=q$ from $P_1$ toward large volume at the origin, with the arrows giving the direction of time. The dashed gray lines are other segments of the constraint surface, which this orbit does not visit. The black dots mark $P_1$ and the static states $S_1$, $S_2$ and $S_3$, while the unmarked peaks at $q=3\pi/2$ and $5\pi/2$ are the static states $P_3$ and $P_5$. The upper right panel shows the volume on a logarithmic axis, with $2v_1$ marked by the dashed line. The lower left panel shows the scalar density, which equals the LQC bound (dashed line) on the plateau and decreases as the universe expands. The lower right panel shows the equation of state, which rises from $w=-1$ (dashed line) toward the stiff fluid value $w=1$.
}
\label{fig:pg_one}
\end{figure*}

Figure~\ref{fig:pg_one} follows only the last link of Eq.~\eqref{eq:pg_chain}. The upper left panel shows the straight orbit $\lambda b=q$ from $P_1$ toward the origin. The dotted segment from $S_1$ to $P_1$ in Fig.~\ref{fig:pg_constraint} is not part of this solution.
The upper right panel shows the volume near $2v_1\simeq7.0\times10^3$, with expansion becoming visible near $t=998$. Here $v_1$ is evaluated at the threshold matter scale, so the numerical plateau volumes in Figs.~\ref{fig:pg_small} and~\ref{fig:pg_one} should not be compared by simply multiplying by two. The contrast is clearest in the lower panels. In the lower left panel the density is already at its maximum on the plateau and decreases as the universe expands, rather than first rising to a peak. In the lower right panel $w$ increases from $-1$ toward $1$, without the large negative excursion near $S_1$. A volume plateau by itself would not distinguish the two emergent solutions. The density on it and the subsequent evolution of the Hubble rate distinguish them.

\subsection{Geometric bounce of a contracting universe for $\xi>1$}
\label{sec:pg_large}

Above the threshold the orbit contracting from large volume remains in the strip around $q=0$. It reaches the point $B$ at $\lambda b=\pi/2$ and $q_{\rm b}=\arcsin(\xi^{-1/2})<\pi/2$. Here $H$ vanishes because the density reaches the LQC bound, but unlike at $P_1$, $\rho+P>0$. The Raychaudhuri equation then gives $\dot H>0$, so this is a minimum of the volume reached in finite time. The scalar never reaches its kinetic ceiling on this orbit, and no part of the evolution requires the interval of null energy violation responsible for the bounce in Sec.~\ref{sec:numepspos}. The volume and equation of state at the bounce are
\begin{equation}
v_b=\frac{\lambda_\phi p_\phi}{\arcsin(\xi^{-1/2})},\qquad
w_b=2\sqrt{\xi-1}\,\arcsin\!\left(\xi^{-1/2}\right)-1 .
\label{eq:pg_vb}
\end{equation}
The density at the bounce is the same as in standard LQC, but the volume and the pressure differ. At the same $p_\phi$ and volume the polymerized scalar has a lower density than the Schr\"odinger scalar, so that the universe must contract further to reach the same bound. The bounce volume is therefore smaller than the standard LQC value $v_b^{\rm LQC}=\sqrt{\xi}\,\lambda_\phi p_\phi$.
The value of $w_b$ tends to the stiff value as $\xi$ increases and to $-1$ as $\xi\to1^+$. In the latter limit the bounce volume approaches $2v_1$, but the orbit at the threshold does not bounce at that volume. It is asymptotic to $P_1$. For $\epsilon=0$ the volume is symmetric about the bounce and $H$ is antisymmetric. The largest magnitude of $H$ is $1/(2\gamma\lambda)$, attained at half the LQC density, not at the bounce itself. A shift of the bounce volume with the matter lattice scale was also found for Gaussian states in Ref.~\cite{Hassan_new}. In the effective model considered here the fractional shift depends only on $\xi$ and not on $p_\phi$.

\begin{figure*}[t]
\centering
\begin{minipage}[t]{0.35\textwidth}
\centering
\includegraphics[width=\linewidth]{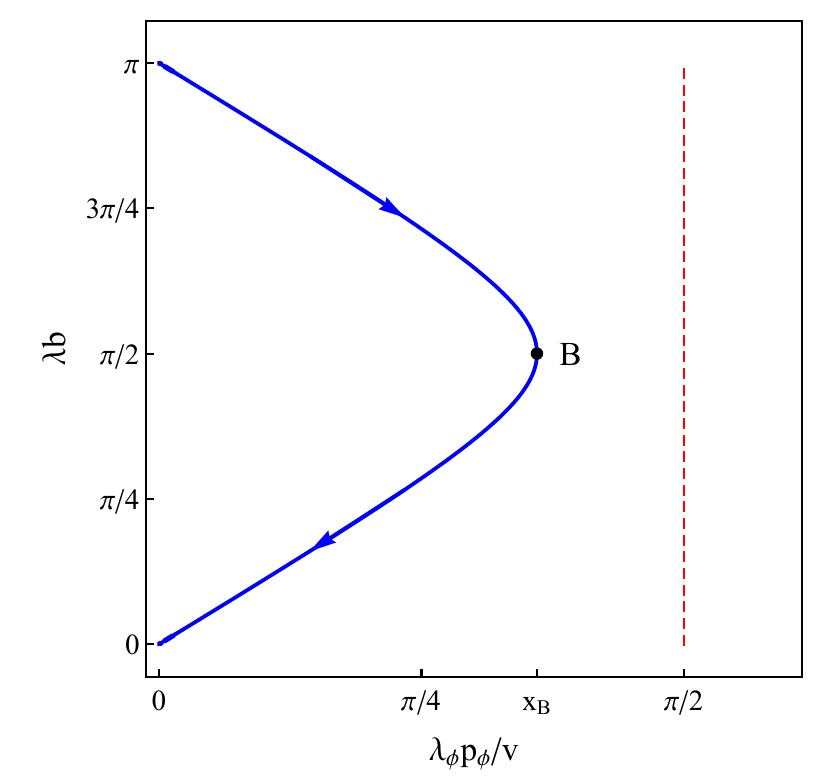}
\end{minipage}\hfill
\begin{minipage}[t]{0.48\textwidth}
\centering
\includegraphics[width=\linewidth]{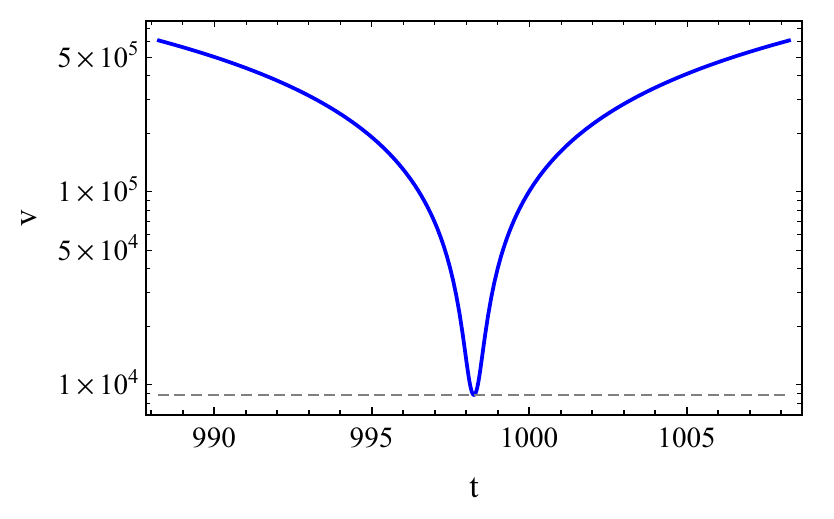}
\end{minipage}

\vspace{8pt}
\begin{minipage}[t]{0.48\textwidth}
\centering
\includegraphics[width=\linewidth]{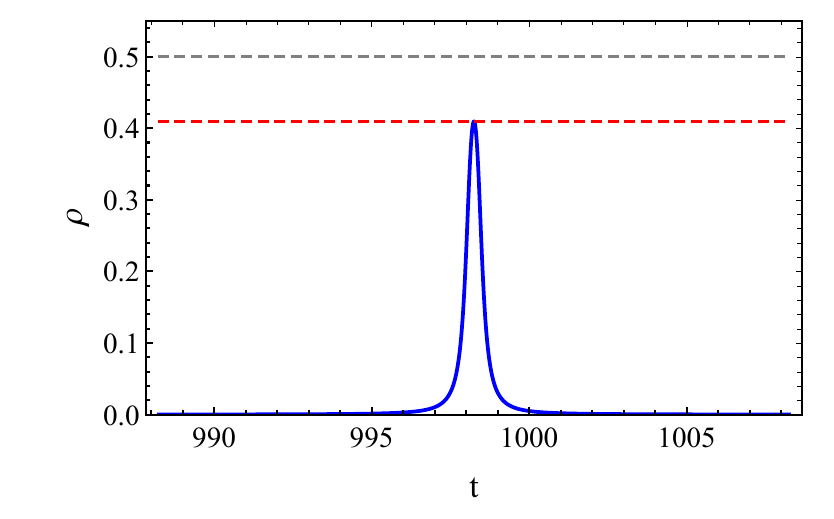}
\end{minipage}\hfill
\begin{minipage}[t]{0.48\textwidth}
\centering
\includegraphics[width=\linewidth]{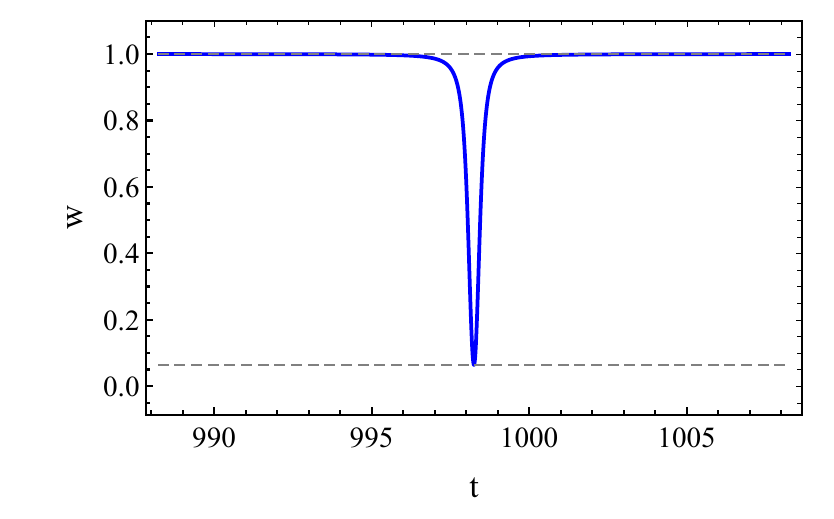}
\end{minipage}
\caption{Evolution at $\epsilon=0$ for $\lambda_\phi=\ell_{\rm Pl}^2$ ($\xi\simeq1.22$), with the same initial data as in Fig.~\ref{fig:pg_small}. The upper left panel shows the orbit through $B$ at $\lambda b=\pi/2$ and $q=q_{\rm b}$, marked $x_B$ on the axis. The red dashed line marks $q=\pi/2$. The upper right panel shows the volume on a logarithmic axis with the bounce volume marked by the dashed line. The lower left panel shows the scalar density, the LQC bound in red and the kinetic ceiling in gray. The lower right panel shows the equation of state, with dashed lines at the stiff value and the value at the bounce.}
\label{fig:pg_large}
\end{figure*}

Figure~\ref{fig:pg_large} shows the evolution at the Planck area, for which $\xi\simeq1.22$. In the upper left panel the contracting orbit enters from the vicinity of $(0,\pi)$ in the $(q,\lambda b)$ plane, reaches $q_{\rm b}\simeq1.13$ at $B$ and returns toward $(0,0)$ on expansion. It stays to the left of $q=\pi/2$. In the upper right panel the volume has a smooth minimum $v_b\simeq8.84\times10^3$ near $t=998$, with no plateau. This volume is below the standard LQC value of about $1.1\times10^4$ for the same scalar momentum but above $2v_1$ at this matter scale. In the lower left panel the density peaks near $0.409$, below the kinetic ceiling of $0.5$. The lower right panel shows $w$ falling from the stiff value to about $0.064$ at the bounce and returning toward $1$. Thus the absence of a plateau here does not mean the matter polymerization is negligible. Its effect is evident in the pressure at the bounce even though it does not supply the turning mechanism. The constraint residual is at the level of $10^{-19}$ or smaller in this run. Section~\ref{sec:pgo_large} returns to this example with dust of either sign.

\subsection{Loitering near the threshold and the jump in the limiting volume}
\label{sec:pg_threshold}
The three examples distinguish the possible histories, but they do not show the way the solutions approach the threshold from either side. Just below the threshold a contracting universe  passes close to the location of $P_1$ and spends a long time there before it continues toward $S_1$. Just above the threshold it again spends a long time in the same neighborhood but returns to large volume. The contracting solutions can therefore remain close during loitering even though their later histories differ. At $\xi=1$ there is no departure from that neighborhood on the contracting orbit. It tends to $P_1$ only as $t \rightarrow \infty$. Close to the threshold, the distance of closest approach to $P_1$ decreases as $|1-\xi|^{1/2}$. The approach and the departure together then take a time
\begin{equation}
\Delta t \simeq \frac{1}{\nu_1}\ln\frac{1}{|1-\xi|}+O\!\left(\frac{1}{\nu_1}\right),
\end{equation}
in agreement with the logarithmic growth found in our numerical solutions over $10^{-7}\leq|1-\xi|\leq 10^{-4}$.

The limiting volume of the contraction is therefore discontinuous at the threshold. For $\xi<1$ it is $v_1$, however close $\xi$ is to one, while at $\xi=1$ it is $2v_1$. The solutions reflect this change only through time, since the later contraction toward $S_1$ is pushed to ever later times as $\xi\to 1^-$. From above there is no such jump, because the bounce volume in Eq.~\eqref{eq:pg_vb} approaches $2v_1$ as $\xi\to 1^+$, while the return to large volume is delayed in the same way. Without the perturbation, modeled as dust, the two density bounds thus determine which static state the contracting orbit can approach. In Sec.~VI we add a small amount of dust and examine whether the universe passes through that neighborhood or turns around there.

\section{Singularity resolution with polymerized gravity and matter in the presence of a perturbation}
\label{sec:pgoffset}
Without a perturbation, a contracting universe with $\xi\leq1$ approaches a static state only in the infinite future, at zero density below the threshold and at the LQC density at the threshold. The Hubble rate tends to zero in both cases, but at opposite ends of the allowed density interval. This distinction matters as soon as a small dust energy is added. In Sec.~\ref{sec:dust} only the lower limit on the density was relevant, and ordinary dust allowed the universe to continue contracting. With polymerized gravity there is also an upper limit, and ordinary dust can instead bring contraction to an end. The issue is then not only whether the emergent past survives, but whether a contracting universe can be joined to an expanding one while the volume is still macroscopic.

As before, $E$ is the constant pressureless dust energy and $\epsilon=-E$. We take $\epsilon<0$ for ordinary positive energy dust and include $\epsilon>0$ to exhibit the effect of reversing the sign. We continue to denote the scalar density by $\rho$. The density in the modified Friedmann equation is now $\rho-\epsilon/v$, which must lie between zero and $\rho^{\rm LQC}_{\rm max}$. The comparison below is for $|\epsilon|=10^{-8}$ with the same initial volume and scalar momentum as in Eq.~\eqref{eq:initcl}.

\subsection{A fluctuation near the two families of static states}
\label{sec:pgo_signs}

With the fluctuation modeled as dust, the relation between the two angles becomes
\begin{equation}
\sin^2(\lambda b)=\xi\sin^2 q-\frac{\epsilon}{\rho_{\rm max}^{\rm LQC}\,v},\qquad q=\frac{\lambda_\phi p_\phi}{v}.
\label{eq:pgo_anglerel}
\end{equation}
Consider first a contracting universe approaching the volume of $S_n$. The scalar density falls toward zero, so positive dust energy keeps the total density away from zero and contraction continues through $v_n$. Negative dust energy has the opposite effect. The scalar density falls to $\epsilon/v$ before $v_n$ is reached, and the total density vanishes while the scalar is still in the interval of null energy violation. The geometric density bound plays no role in this turn.

Near $P_k$ the dust competes not with a small scalar density, as it does near $S_n$, but with the small difference between the scalar density and the geometric bound.
 Positive dust energy can make up that difference before the scalar reaches its ceiling, so $H$ vanishes at the LQC density. Negative dust energy instead keeps the total density below the bound even at the scalar maximum, and the universe can pass through that neighborhood. This explains why a dust contribution that is negligible compared with the density on a high density plateau can still decide the fate of the universe. In particular, passage near $P_1$ and passage near $S_1$ require opposite signs. The points $P_k$ and $S_n$ refer to the unperturbed static solutions, and a passage or a turn near one of them does not require the perturbed orbit to reach the static point. From Eq.~\eqref{eq:pgo_anglerel}, the distance of closest approach to $P_k$ in the $(q,\lambda b)$ plane is of order $[|\varepsilon|/(\rho^{\rm LQC}_{\max}v)]^{1/2}$. The time spent near $P_1$ is then
\begin{equation}
\Delta t\simeq\frac{1}{\nu_1}\ln\frac{2v_1\rho^{\rm LQC}_{\max}}{|\varepsilon|}, \label{eq:P1loiter}
\end{equation}
which is about 3 time units for $|\varepsilon|=10^{-8}$. It diverges as $\varepsilon\to0$, but only logarithmically. The infinite time needed to approach a static state thus belongs only to $\varepsilon=0$. With dust of either sign, the universe passes the static state or turns around near it in a finite time.

\subsection{Loitering passage and low density bounce for $\xi<1$}
\label{sec:pgo_small}

\begin{figure*}[t]
\centering
\begin{minipage}[c]{0.48\textwidth}
\centering
\includegraphics[width=\linewidth]{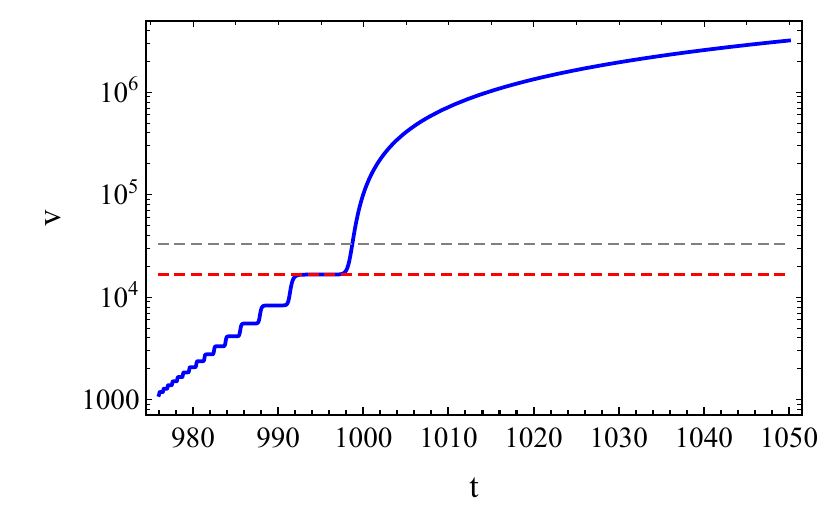}
\end{minipage}\hfill
\begin{minipage}[c]{0.48\textwidth}
\centering
\includegraphics[width=\linewidth]{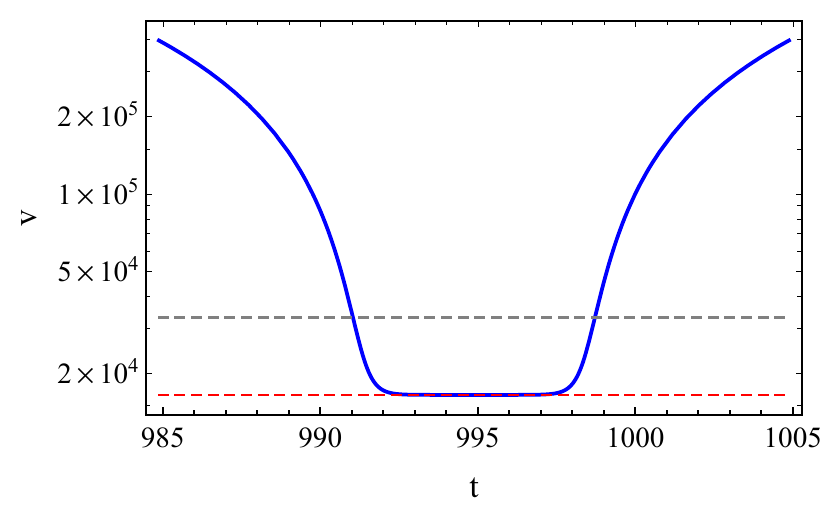}
\end{minipage}
\caption{Volume on a logarithmic axis for $\lambda_\phi=\Delta$ ($\xi\simeq 0.046$) with polymerized gravity. The left panel shows the loitering passage for $\epsilon=-10^{-8}$ and the right panel the loitering bounce for $\epsilon=+10^{-8}$. The dashed lines mark $v_1$ (red) and $2v_1$ (gray).
}
\label{fig:pgo_small}
\end{figure*}

For $\lambda_\phi=\Delta$ the scalar density is bounded well below the LQC density. The question near each $S_n$ is therefore still whether the total density reaches zero, as it was with classical gravity. The left panel of Fig.~\ref{fig:pgo_small} shows the solution with positive dust energy, which expands with time. Read backward in time, or equivalently for its time reverse, the contraction slows as the scalar density falls near each $v_n$, but the dust keeps the Hubble rate from vanishing and the volume decreases again between successive plateaus. The stairway in the volume is a record of these passages, and not of repeated changes from contraction to expansion. In the right panel the dust energy is negative. The first plateau is also the last one on the contracting branch, because the total density vanishes just above $v_1$ and the universe expands again. This is the low density bounce of Fig.~\ref{fig:cl_epspos}, now with polymerized geometry. Both solutions remain close to those with classical gravity in Figs.~\ref{fig:cl_epsneg} and~\ref{fig:cl_epspos}, since for the area gap the Hubble rate is reduced by at most about $2.3\%$.

For ordinary dust, the agreement with classical gravity does not extend to arbitrarily small volumes. The dust density increases as the volume decreases, whereas the scalar density cannot exceed its kinetic ceiling. In this example the dust alone exceeds that ceiling below $v\simeq5\times10^{-7}$. Continuing the effective equations further would bring the dust density up to the LQC scale at a volume of order $|\epsilon|/\rho^{\rm LQC}_{\rm max}\simeq2.4\times10^{-8}$. This estimates the scale of a formal turn, not its exact location. It is far below the Planck volume. Thus the absence of a macroscopic bounce in the positive dust evolution is not remedied, within the regime of validity used here, by the existence of an upper density bound in the effective equations.

\subsection{Big bounce with loitering and loitering bounce for $\xi=1$}
\label{sec:pgo_one}

\begin{figure*}[t]
\centering
\begin{minipage}[c]{0.48\textwidth}
\centering
\includegraphics[width=\linewidth]{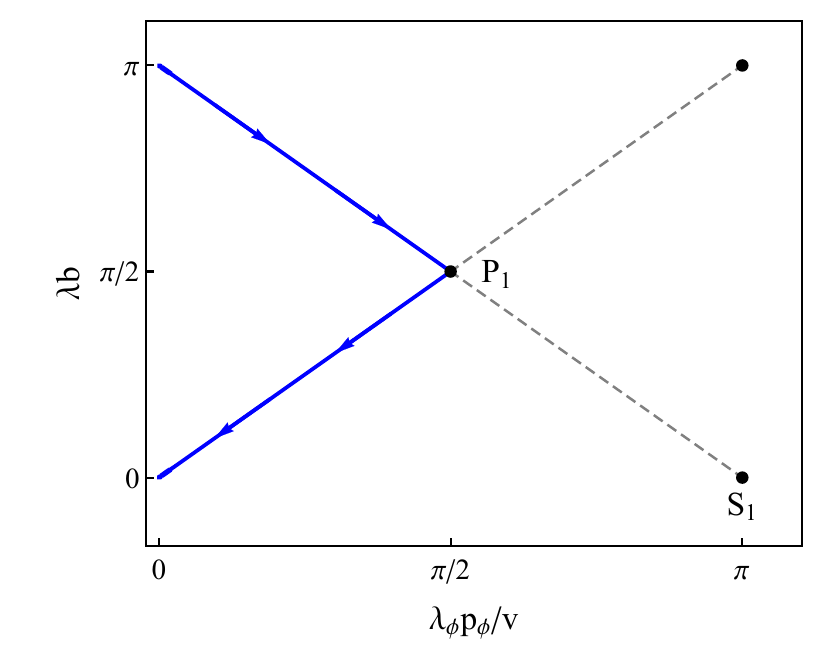}
\end{minipage}\hfill
\begin{minipage}[c]{0.48\textwidth}
\centering
\includegraphics[width=\linewidth]{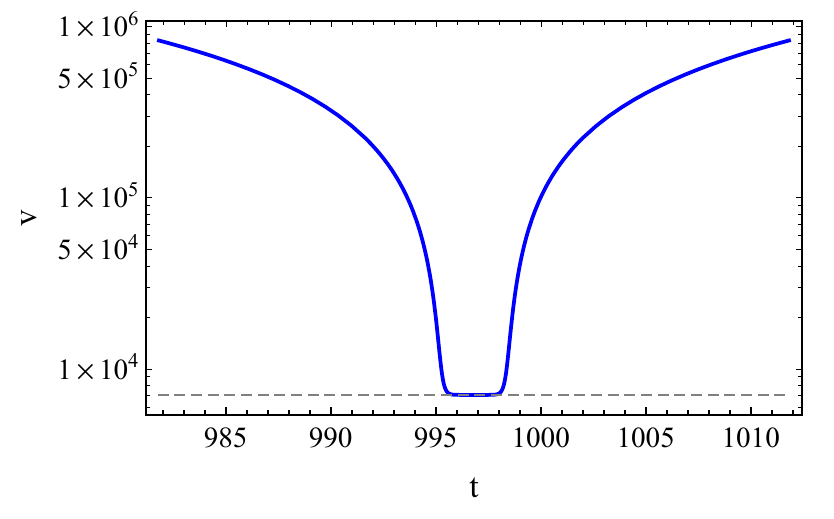}
\end{minipage}

\vspace{8pt}
\begin{minipage}[c]{0.48\textwidth}
\centering
\includegraphics[width=\linewidth]{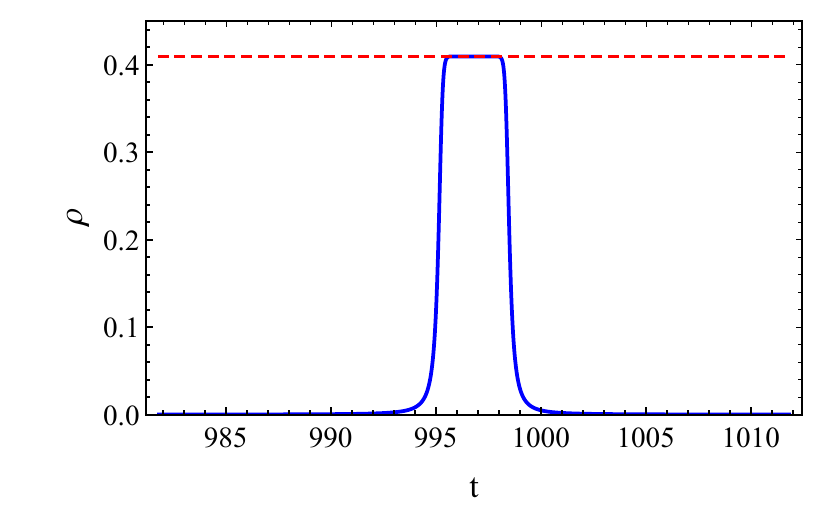}
\end{minipage}\hfill
\begin{minipage}[c]{0.48\textwidth}
\centering
\includegraphics[width=\linewidth]{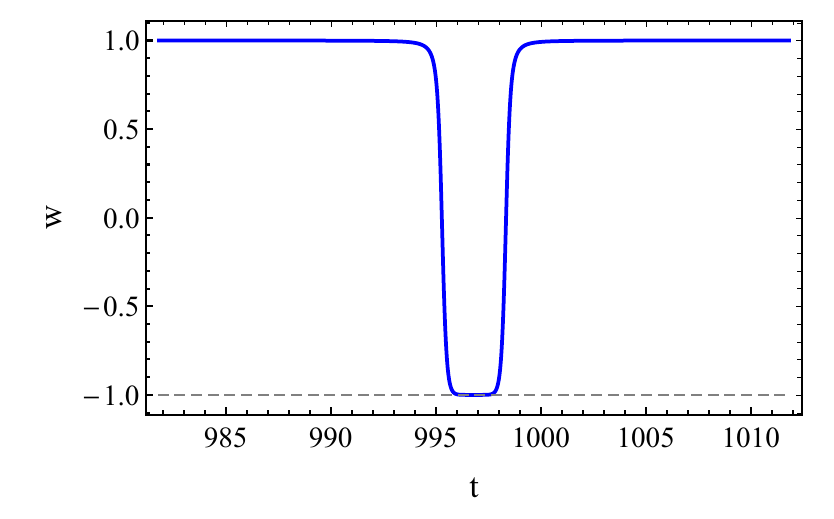}
\end{minipage}
\caption{Evolution at $\xi=1$ for $\epsilon=-10^{-8}$. The upper left panel shows the orbit turning near $P_1$, with other links of the zero offset constraint in dashed gray. The upper right panel shows the volume on a logarithmic axis, with $2v_1$ marked by the dashed line.  The lower left panel shows the scalar density, with the LQC bound as the dashed line. The lower right panel shows the scalar equation of state during the approach to and departure from the plateau.}
\label{fig:pgo_neg}
\end{figure*}

The contracting orbit from large volume is now directed toward $P_1$, not $S_1$. Without dust it takes infinite proper time to approach $P_1$ and cannot proceed along the segment leading toward $S_1$ in Eq.~\eqref{eq:pg_chain}. Both signs of dust remove this asymptotic behavior. The evolution following the high density plateau depends on the sign, and the difference is not just a shift of the same bounce. For $\varepsilon=-10^{-8}$, shown in Fig.~\ref{fig:pgo_neg}, the universe bounces near $P_1$. The positive dust energy makes up the small difference between the scalar density and the LQC bound. The total density therefore reaches the bound just before the scalar reaches its ceiling, and $H$ vanishes in a finite time. In the upper right panel the volume remains near $2v_1\simeq7.0\times10^3$ through the turn and never approaches $v_1$. The lower left panel shows the rise of the scalar density toward the LQC value. At the bounce the total density, not the scalar density alone, equals $\rho^{\rm LQC}_{\rm max}$. In the lower right panel the scalar has $w$ close to $-1$ during the long interval near the turn. Unlike the bounce at $\xi\simeq1.22$, this one occurs on a plateau. The plateau is present because the orbit comes close to a state that was static without dust, while the actual reversal of contraction is due to the geometric bound. The low density neighborhood of $S_1$ is never visited.

For $\epsilon=+10^{-8}$ the universe contracts through the first high density neighborhood instead. As the scalar reaches its ceiling, the negative dust term leaves a small deficit in the total density from the LQC bound. The Hubble rate is small but is still negative. Once the universe has passed this neighborhood, the scalar density decreases toward the zero at $S_1$. The same dust term that kept the total density below the upper bound now brings it to the lower one, and contraction ends just above $v_1$. The dust has not become large in any absolute sense. Rather, the relevant comparison is now with a scalar density tending to zero, not with a deficit from a maximum.

\begin{figure*}[t]
\centering
\begin{minipage}[c]{0.48\textwidth}
\centering
\includegraphics[width=\linewidth]{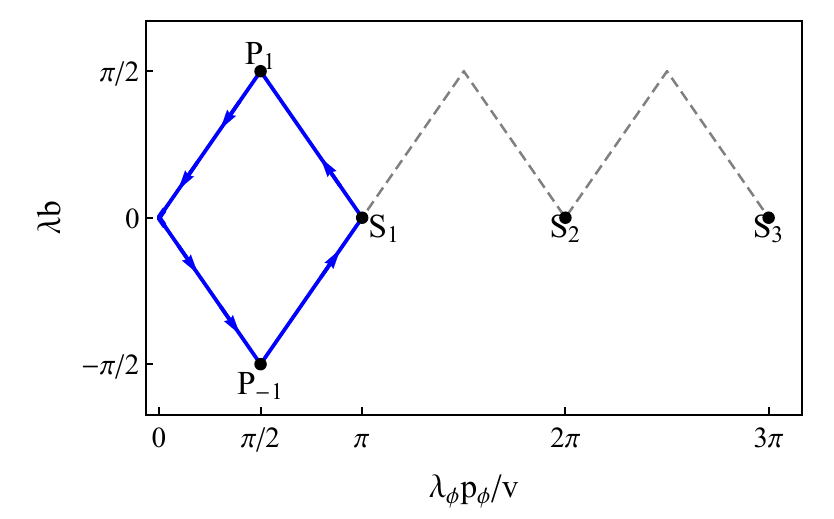}
\end{minipage}\hfill
\begin{minipage}[c]{0.48\textwidth}
\centering
\includegraphics[width=\linewidth]{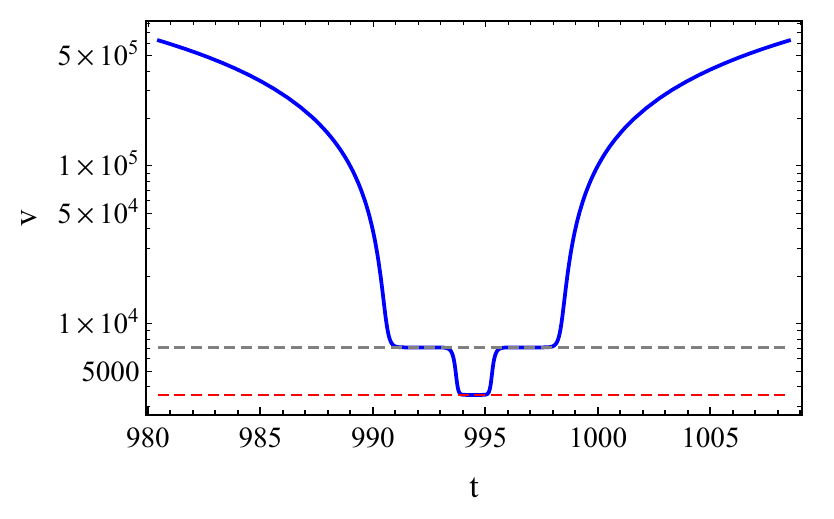}
\end{minipage}

\vspace{8pt}
\begin{minipage}[c]{0.48\textwidth}
\centering
\includegraphics[width=\linewidth]{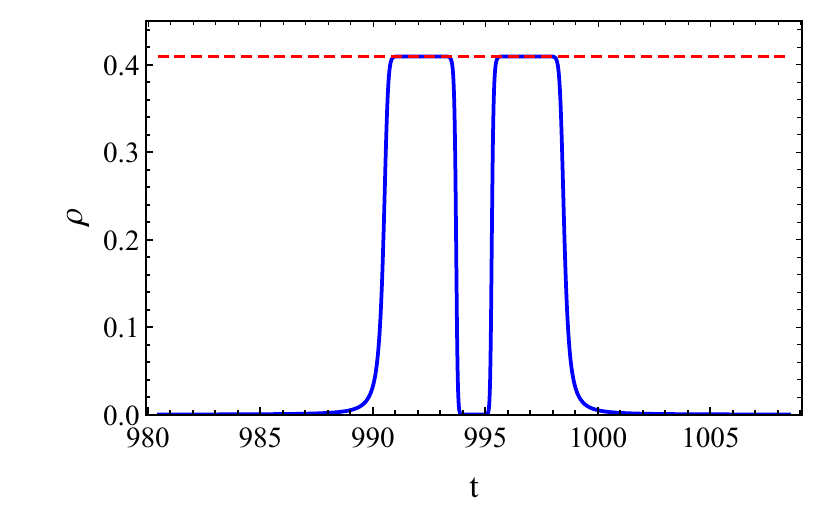}
\end{minipage}\hfill
\begin{minipage}[c]{0.48\textwidth}
\centering
\includegraphics[width=\linewidth]{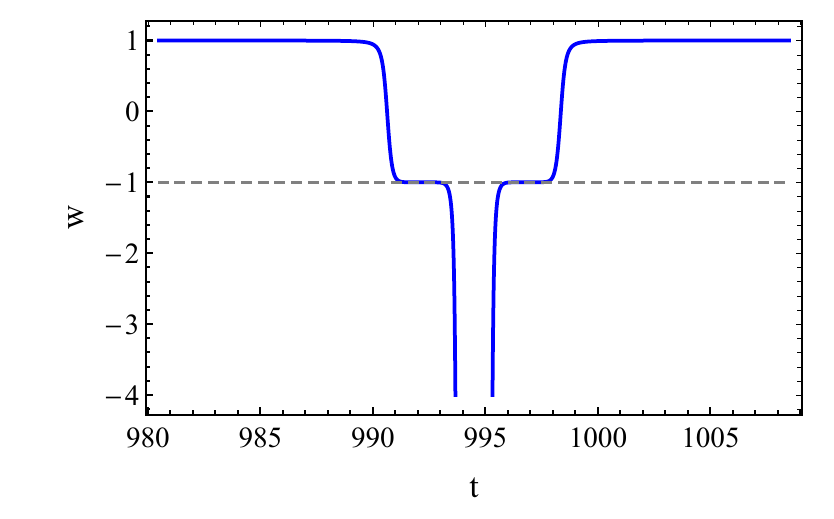}
\end{minipage}
\caption{Evolution at $\xi=1$ for $\epsilon=+10^{-8}$. The upper left panel shows the contracting and expanding branches passing the high density neighborhoods on either side of the turn near $S_1$. The upper right panel shows the volume on a logarithmic axis with the reference volumes $2v_1$ and $v_1$. The lower left panel shows the scalar density on the two outer plateaus and near the reflection. The lower right panel shows $w$ near $-1$ on the outer plateaus and its narrow dip at the reflection, which extends far below the range shown.}
\label{fig:pgo_pos}
\end{figure*}

The upper left panel of Fig.~\ref{fig:pgo_pos} shows this passage and the subsequent turn near $S_1$, followed by another passage through a high density neighborhood on the expanding branch. Here $P_{-1}$ denotes the state $P_1$ on the contracting branch, at $\lambda b=-\pi/2$, which is equivalent to $\lambda b=\pi/2$ in Fig.~\ref{fig:pgo_neg}.
The upper right panel shows two intervals near $2v_1$ with a lower plateau near $v_1\simeq3.5\times10^3$ in between. The lower left panel shows why the outer plateaus cannot be interpreted as bounces. The scalar density is close to the LQC density there, but the total density does not reach that bound and the sign of $H$ does not change on either plateau. At the middle plateau the scalar density is instead small and cancels the negative dust contribution at the turn. The lower right panel shows $w$ close to $-1$ on the outer plateaus and a sharp negative excursion near the turn, where the scalar density in the denominator of $w$ is small. As with classical gravity, this excursion is not a divergence of the curvature. There are two high density episodes in this history, but the universe bounces only once and at low density.

\subsection{Big bounce for $\xi>1$}
\label{sec:pgo_large}

Away from the threshold the geometric bounce can occur before the orbit reaches either neighborhood in which the dust is decisive. In the Planck area example of Fig.~\ref{fig:pg_large}, with $\xi\simeq1.22$, the contracting branch still reaches $\lambda b=\pi/2$ before $q=\pi/2$ for either sign of the dust energy. The scalar density at the bounce is $\rho_b=\rho^{\rm LQC}_{\rm max}+\epsilon/v_b$, since the total density there is fixed at the LQC bound. The fractional correction to the scalar density for the dust energy used here is about $3\times10^{-12}$, much smaller than the fractional separation of the two bounds. Neither trajectory passes near a static state and neither loiters in this example. The curves near the bounce are indistinguishable on the scale of Fig.~\ref{fig:pg_large}, so the solution without dust suffices for that comparison.

This agreement concerns only the bounce. In the dilute regime the scalar density decreases as $v^{-2}$, faster than the dust term. Positive dust energy eventually dominates, while negative dust energy produces a recollapse at very large volume, near $p_\phi^2/(2\epsilon)$. Also, the small correction found at $\xi\simeq1.22$ is not grounds for neglecting dust arbitrarily close to the threshold. 
The dust becomes important when $|\xi-1|\lesssim|\epsilon|/(\rho_{\rm max}^{\rm LQC}\,2v_1)$, which is about $3.5\times 10^{-12}$ for the data used here.

Returning to the issue raised in Sec.~\ref{sec:dust}, ordinary dust does not prevent a macroscopic resolution in the examples at the threshold and at the Planck area. At the area gap it leads instead to a passage whose formal geometric turn lies outside the macroscopic regime. The negative dust solutions help distinguish these outcomes. At the Planck area the same geometric mechanism works for either sign. At equality the two signs give macroscopic bounces at opposite ends of the allowed density interval. 

These outcomes assume that the energy of the perturbation does not change sign. If it does, one expects that the sign near each static state decides what happens there. At $\xi=1$, for example, a contracting universe passes $P_1$ if the energy is negative there. If the energy has become positive when the universe comes close to $S_1$, it passes this state as well, and then bounces near $P_3$ if the energy remains positive. A universe can thus pass several static states before it bounces. Such multi-step histories are absent for dust, whose energy is constant, and we do not study them here.

\section{Summary}

\lb{sec:summary}
For two decades the standard treatment in LQC has polymerized geometry alone, and with matter in the Schr\"odinger representation the big bounce has proved robust \cite{Ashtekar:2006wn,Ashtekar:2011ni}. This leaves an asymmetry between geometry and matter. Background independent representations of the scalar field are known \cite{Kaminski:2005nc,Kaminski:2006ta}, and a scalar field coupled to gravity has been quantized in this way in the full theory \cite{Domagala:2010bm}, but to extract the cosmological dynamics from the full theory remains a challenge. A homogeneous universe provides a simpler setting, in which the asymmetry can be removed and its consequences found explicitly. In this manuscript we have shown that when matter is polymerized along with geometry, the big bounce is no longer the only way to replace the big bang. Each sector brings its own bound on the energy density, and the competition between the two sets the fate of a contracting universe. Polymer geometry supplies an energy density at which the universe can bounce, while polymer matter decides whether the scalar field can ever take the universe there.

Polymer matter changes the past of the universe even when gravity is classical. The energy density of the scalar field is periodic in its rescaled momentum and vanishes at a sequence of finite volumes, each of which is an unstable static state with no classical analog. These volumes grow with the scalar momentum, so that the largest of them can be macroscopic. Near a static state the universe loiters, with its volume on a long plateau, and the equation of state of the field mimics a phantom fluid on the side of larger volume and an ekpyrotic fluid on the side of smaller volume. In standard LQC the bounce requires no violation of the energy conditions by matter. Here, in contrast, polymer matter violates the null energy condition on the larger volume side of each static state, and this lets the Hubble rate grow from zero as the universe expands away from a state of vanishing density.

In the absence of a perturbation, this structure results in an emergent past. The static state lies at a finite volume, but the time needed to reach it is infinite, because the rate of change of the volume vanishes in proportion to the distance from it. The expanding solution which reaches large volume therefore tends to the static state of largest volume only as the proper time goes to minus infinity. It is already expanding at every finite time, with no tuning of initial data.  We identify it as an emergent universe in the sense of Refs.~\cite{Eddington1930,Lemaitre1931,EllisMaartens2004}, now in a spatially flat model where the discreteness of the matter sector plays the role of positive spatial curvature. Since the Hubble rate tends to zero in the past, so does its average, and the theorem of Borde, Guth and Vilenkin, which requires this average to be positive, does not apply \cite{Borde:2001nh}. This solution is not a bounce. Its time reverse is a separate solution, a contracting universe which tends to the same state only in the infinite future.

However, this emergent past is fragile, because it does not survive even a small perturbation, which we model here as pressureless dust whose energy in the fiducial cell is constant and can have either sign. The infinite time needed to approach a static state belongs only to the solution in which the scalar field is the only source of energy. Near a static state of vanishing density the energy density of the scalar field is exponentially small, so that any perturbation with a nonzero energy density there dominates, irrespective of its origin. The universe then spends only a finite time near the static state, which depends on the size of the perturbation only logarithmically, while the sign of its energy decides the outcome. With classical gravity, a perturbation with positive energy, which is the ordinary case, sends a contracting universe through the whole sequence of static states in a loitering passage, and far below the Planck volume the evolution becomes that of classical dust with a big bang singularity. With negative energy the universe instead turns around near the first of these states in a loitering bounce at low energy density, and for dust it later recollapses at very large volume. We do not claim that a perturbation with negative energy is realized in this model, but the loitering bounce shows that, with such a perturbation, polymer matter can join contraction to expansion without any input from quantum geometry. 
If the sign of the energy changes during the evolution, one expects richer histories, in which the universe passes some of the static states and turns around at a later one. If this sign is random at each static state, with equal probabilities, the universe performs a symmetric random walk on the sequence of static states, as shown in Sec.~\ref{sec:near}. With classical gravity, and also for $\xi<1$ as long as the total density stays below the LQC bound, a universe contracting from large volume then reaches the static state of volume $v_n$ before it returns with probability only $v_n/v_1$. This is small when $v_1$ is macroscopic and $v_n$ is close to the Planck volume, so the return is very likely to occur while the effective description is still valid. This result rests on the assumed randomness of the sign, and it does not hold for a perturbation such as dust, whose energy has a fixed sign.


The existence of a regular solution is therefore different from the resolution of the singularity. Our findings agree with the earlier suggestion that matter polymerization alone is not enough to resolve it \cite{Hassan:2017cje}, at least for a perturbation with positive energy. The question is then whether a resolution at macroscopic volume which holds for either sign of the perturbation is possible once geometry is polymerized as well. We find that the matter scale then decides which part of the constraint surface a contracting universe can reach, through the ratio $\xi$ of the matter bound to the geometric bound.

The resulting possibilities are organized in the phase diagram of Fig.~\ref{fig:phase}, which has standard LQC at one edge and classical gravity, with the static states of polymer matter \cite{Hossain:2009ru}, at the other. For $\xi<1$ the matter ceiling is reached first and the static states remain accessible. If the polymerization scale of matter is chosen as the area gap in standard LQC, then $\xi\approx 0.046$ and quantum geometry is present in the equations but nearly dormant in the dynamics, so that the emergent past and the two loitering outcomes survive. However, an upper bound on the energy density does not by itself guarantee a resolution at macroscopic volume as in standard LQC. For a perturbation with positive energy the total density reaches the LQC bound only once the density of the perturbation has become comparable to it, and for the small perturbation considered here this happens far below the Planck volume, where the effective description is not expected to hold. If the effective dynamics is nevertheless assumed to hold at arbitrary scales, a bounce as in standard LQC is expected after the loitering passage, with the universe expanding back through the static states.

Above the threshold $\xi=1$ the geometric bound is reached first. The static states remain on the constraint surface, but a band of the rescaled momentum is now forbidden and they are cut off from a universe contracting from large volume. Away from the threshold the big bounce is then recovered for either sign of a small perturbation, at the same total energy density as in standard LQC. However, polymer matter is still visible at the bounce, which takes place at a smaller volume than for a scalar field with the same momentum in the Schr\"odinger representation. Moreover, when the matter scale is the Planck area, for which $\xi\approx 1.22$, the field is nearly pressureless at the bounce rather than stiff. The persistence of the bounce and its shift with the matter scale, found for Gaussian states with both sectors polymerized \cite{Hassan_new}, thus have a natural place on the geometric side of the diagram, although we do not claim that the two choices of states lead to the same dynamics.

When the two density bounds coincide, which happens at $\xi=1$, geometry and matter together give rise to static states at the LQC density which neither sector produces alone, and in these states the scalar field has the equation of state of a cosmological constant although the universe does not expand. In the absence of a perturbation the past is again emergent, with the expanding universe tending to the largest of these states only in the infinite past, now at the maximal rather than the vanishing energy density. A small perturbation of either sign removes this past and leads to a bounce at macroscopic volume, but the mechanism of the bounce depends on the sign. If the energy of the perturbation is positive, the universe loiters on the large volume side of the largest of these states and bounces there at the LQC density because of quantum geometry. If the energy is negative, the universe loiters near the same state but continues to contract, bounces at low energy density near the first static state of vanishing density because of polymer matter, and loiters again at high density as it expands, so that both sectors shape a single history. Thus, even though the bounce at the threshold survives a change in the sign of the perturbation, the mechanism which produces it does not remain the same.

The two natural choices of the matter scale $\lambda_\phi$, the area gap and the Planck area, fall on opposite sides of the threshold, which lies at $\lambda_\phi\approx 1.1\,\ell_{\rm Pl}^2$. Neither introduces a free parameter beyond the Barbero-Immirzi parameter, and yet they lead to qualitatively different pasts. Apart from an extremely narrow interval just below the threshold, whose width is set by the energy of the perturbation, a macroscopic resolution which holds for either sign of a small perturbation requires $\xi\geq 1$, and of these two choices only the Planck area meets this condition. The choice of the matter scale therefore decides the way the singularity is resolved and, for a perturbation with positive energy, whether it is resolved at macroscopic volume at all.

Our analysis of the homogeneous massless scalar field rests on the effective description, which has been tested numerically in LQC \cite{Diener:2014mia,Singh:2018rwa} and which we have assumed to remain valid for polymer matter at large volume and large scalar momentum. Testing this assumption against the quantum dynamics of polymerized matter is a natural next step, especially near the static states where a small correction can matter. For instance, Gaussian states of finite width were found to give an effectively de Sitter past with classical gravity \cite{Hossain:2009ru}, and it will be important to understand the way the spread of the state affects the static states at macroscopic volume. The loitering times and the transitions between static states are studied further in Ref.~\cite{PengSingh:inprep}.

The large positive equation of state on the smaller volume side of the static states motivates an investigation of anisotropies, since an ekpyrotic phase is known to suppress them in the classical theory \cite{Erickson:2003zm}, and in LQC ekpyrotic potentials were found to reduce their relative strength across the bounce in a large majority of simulations of Bianchi-I and Bianchi-IX spacetimes \cite{Brown:2024ekp}. Whether polymer matter can do the same without a potential is an open question. It is also important to extend this analysis to a massive scalar field, where the momentum of the field is no longer conserved and the potential contributes to the energy density. A static state of vanishing density then requires that the potential is also negligible there, while inflation requires a potential which dominates at a later stage. The way the singularity is resolved can thus become tied to the shape of the inflationary potential, which is not the case for the big bounce in standard LQC when the kinetic energy dominates. This case will be presented in Ref.~\cite{LiSainiSingh:inprep}. Since the loitering phases fix the background on which cosmological perturbations evolve, and can last much longer than the big bounce, it will be interesting to follow the modes through them and to explore whether polymerized matter leaves an imprint on the primordial spectrum and on the cosmic microwave background which differs from that of standard LQC. The history of the universe before inflation is different in each regime of Fig.~\ref{fig:phase}. Such an imprint, if it survives inflation, would therefore carry information on the ratio of the two density bounds, and with it on the discreteness scale of matter. The way matter is quantized in our universe, which standard LQC takes as given, may then become a question for cosmological observations.

\begin{acknowledgments}
We thank Mah Noor Jamil, Meysam Motaharfar,  Kreesha Panchal, Evan Peng, and Preston Phillips for various discussions. B.-F. L. is supported by the National Natural Science Foundation of China (NNSFC) under Grant No. 12005186. S. S. is supported by Guru Jambheshwar University of Science \& Technology, India, through Seed Money Grant Endst. No. DR\&D/2025/103-10. P. S. is supported by NSF Grant No. PHY-2409543.
\end{acknowledgments}

\providecommand{\eprint}{}
\renewcommand{\eprint}[2][]{arXiv:#2}
\bibliography{BibNVar}

\end{document}